\documentclass[10pt,letterpaper,twocolumn]{article}
\usepackage[T1]{fontenc}
\usepackage[utf8]{inputenc}
\usepackage{lmodern}
\usepackage{amsmath,amssymb,amsfonts,bm}
\usepackage{graphicx}
\usepackage[letterpaper,textwidth=7.05in,textheight=9.45in,columnsep=0.24in,centering]{geometry}
\usepackage[font=small,labelfont=bf,labelsep=period]{caption}
\usepackage{microtype}
\usepackage[super,numbers,sort&compress]{natbib}
\usepackage{balance}
\usepackage[hidelinks,hypertexnames=false]{hyperref}
\graphicspath{{figures/}}
\makeatletter
\renewcommand{\section}{\@startsection{section}{1}{\z@}%
  {-2.3ex plus -.4ex minus -.2ex}{1.3ex plus .2ex}%
  {\centering\normalfont\large\bfseries}}
\renewcommand{\subsection}{\@startsection{subsection}{2}{\z@}%
  {-2.1ex plus -.5ex minus -.2ex}{1.2ex plus .2ex}%
  {\centering\normalfont\large\bfseries}}
\renewcommand{\subsubsection}{\@startsection{subsubsection}{3}{\z@}%
  {-1.8ex plus -.45ex minus -.25ex}{1.0ex plus .15ex}%
  {\centering\normalfont\normalsize\bfseries}}
\makeatother

\def\s{{\sigma}}

\def\b{{\beta}}
\begin{document}

\twocolumn[{
\begin{center}
\parbox{.71\linewidth}{\centering\Large\bfseries Long-Range Propagation and Anomalous Transport of Chiral Edge Modes in Kagome Metals
}\par
\vspace{0.85em}
\large
Seigo Nakazawa\textsuperscript{1},
Yuma Murata\textsuperscript{1},
Youichi Yamakawa\textsuperscript{1},
Rina Tazai\textsuperscript{2}, and
Hiroshi Kontani\textsuperscript{1,*}\\[.5em]
\normalsize
\textsuperscript{1}\textit{Department of Physics, Nagoya University, Nagoya 464-8602, Japan}\\[0.18em]
\textsuperscript{2}\textit{Center for Emergent Matter Science, RIKEN, Wako 351-0198, Japan}
\\[.5em]

(\today)
\end{center}

\begin{center}
\begin{minipage}{0.91\textwidth}\small

\noindent\textbf{Abstract.}\enspace
Understanding how chiral edge states emerge and propagate over long distances in metals is a fundamental challenge in quantum transport.
Here we uncover switchable, spectrally isolated chiral edge states at the Fermi level in kagome metals with loop-current (LC) order, without requiring a full bulk gap.
In the single-$Q$ phase, hybridization gaps in the projected bulk spectrum stabilize edge states with nanometer-scale localization lengths. We also find chiral edge modes in finite-width ribbons with triple-$Q$ order.
This discovery leads to two important predictions.
First, the edge-induced anomalous Hall response can rival the bulk triple-$Q$ response even in samples approximately $1\,\mu\mathrm{m}$ wide.
Oppositely directed currents at the two edges generate Hall conductivity and orbital magnetization, whereas parallel currents produce nonreciprocal longitudinal conduction.
Second, we identify a slow edge mode mechanism that suppresses impurity scattering into the bulk, allowing the edge propagation length to reach approximately ten times the bulk mean free path in the unitary regime.
Coherent tunnelling between such states in adjacent layers could contribute to the flux-periodic magnetoresistance observed in an in-plane magnetic field.
These findings provide a microscopic foundation for interpreting transport and possible long-range coherence in microscale kagome devices.
\par\end{minipage}
\end{center}
\vspace{0.4em}
}]

\subsection*{Introduction}

In kagome metals $A\mathrm{V}_3\mathrm{Sb}_5$ ($A=\mathrm{K}$, Rb, Cs), geometrical frustration and electron correlations give rise to a rich variety of quantum phases \cite{Ortiz2020,WilsonOrtiz2024}.
A central question is whether the $2\times2$ charge-density-wave (CDW) phase hosts loop-current (LC) order \cite{STM,STM-Yin,STM-Mad}.
LC order breaks time-reversal symmetry and has long been studied in the context of cuprate superconductors \cite{Varma1997,Bourges2026}.
In kagome metals, microscopic theories have explored how electron correlations drive competing density-wave instabilities \cite{Park2021,ref3,ref4,TazaiSciAdv2022,Tazai2,Wagner2023,Zhan2026}, while phenomenological approaches have addressed the interplay among these orders \cite{Tazai2,Tazai3,Denner2021,Fernandes2026,Wagner2023}.
NMR \cite{Suetsugu,Zheng2026}, magnetic torque \cite{Asaba}, and $\mu$SR \cite{mSR2,mSR4,mSR5} measurements have revealed signatures of orbital magnetism consistent with LC order.
Scanning tunnelling microscopy (STM) with individual Co atoms as magnetic probes has provided further evidence for LC order in CsV$_3$Sb$_5$ \cite{ZhengSTM2026}.
Polar Kerr measurements have yielded conflicting results on time-reversal symmetry breaking \cite{Xu2022,Saykin2023}, while circular dichroism in photoemission has revealed electronic chirality in the CDW phase \cite{Elmers2025} and provided evidence for time-reversal symmetry breaking even above the CDW transition \cite{Cha2026}.
A giant anomalous Hall effect has also been observed in KV$_3$Sb$_5$ \cite{Yang2020}.
The LC phase is sensitive to impurities, uniaxial stress, and magnetic fields \cite{Nakazawa-imp,Moll-KVS,Moll-NatPhys,Tazai3}.
In particular, a magnetic field can select the chirality of the LC order by coupling to its small uniform orbital magnetization $M_{\mathrm{orb}}\ll0.01\mu_B$ \cite{magnetotropic}.
Indeed, weak magnetic fields can switch both the electrical magnetochiral anisotropy (eMChA) \cite{eMChA,Tazai-eMChA} and the electronic chirality probed by quasiparticle interference (QPI) \cite{STM,Nakazawa-QPI}.

Long-range coherence is another striking characteristic of the low-temperature phase of kagome metals.
In CsV$_3$Sb$_5$ (CVS) microdevices, $h/e$-periodic oscillations of the interlayer magnetoresistance in an in-plane magnetic field indicate coherence over distances exceeding the bulk mean free path \cite{ref5}.
Coherent tunnelling between chiral channels at LC domain walls has been proposed as a mechanism for these oscillations \cite{Varma2026}.
%However, the microscopic electronic states that emerge near edges and domain boundaries in the normal LC phase remain unexplored.
These studies motivate investigating the microscopic electronic states at sample edges and domain boundaries in the normal LC phase.
In particular, how LC order generates localized boundary bands in a metallic system and whether these states give rise to sizable transport responses are important open questions.

The electronic states associated with edges and domain boundaries are also of interest for understanding superconductivity in kagome metals. The LC phase has been proposed to stabilize chiral superconductivity \cite{Tazai-chiralSC,ZhouWang2022,WangZengWang2025}, while supercurrent paths along domain boundaries have been discussed in connection with the superconducting diode effect (SDE) \cite{SDE-kagome,SDE-kagome2} and half-period Little--Parks (LP) oscillations \cite{LP1,LP2}. A multicomponent-superconductivity scenario for higher-charge flux quantization has also been proposed \cite{VarmaWang2023}. Edge states in superconducting phases with LC order have also been studied theoretically \cite{ref6}. Nevertheless, understanding the boundary electronic states in the normal LC phase above $T_c$ is an important step toward elucidating these phenomena.

%KON
In this paper, we identify switchable, spectrally isolated chiral edge states at the Fermi level in kagome metals and show how LC order generates them without opening a full bulk gap.
In the single-$Q$ phase, these states are localized within a few nanometers of the edge and lie in hybridization gaps opened by the density wave in the projected bulk spectrum. Similar modes appear in finite-width ribbons with triple-$Q$ order.
%In this study, we establish a microscopic mechanism by which LC order generates chiral edge while the bulk remains metallic. These nanometer-localized states are stabilized by density-wave-induced hybridization gaps in the projected bulk spectrum of the single-$Q$ phase and also emerge in the triple-$Q$ phase.
To elucidate this mechanism, we numerically analyze a kagome lattice model with open boundaries and derive analytical solutions in the single-$Q$ phase.
These solutions reveal how LC-induced band hybridization and open boundaries generate localized edge states.
Reversing the LC order switches the localization edge and propagation direction of the edge states.
This discovery leads to two important predictions.
First, the relative directions of the two edge currents control the anomalous Hall conductivity $\sigma_{xy}$, orbital magnetization $M_{\mathrm{orb}}$, and nonreciprocal longitudinal conductivity $\sigma_{yyy}$.
The edge-induced $\sigma_{xy}$ can be comparable to the bulk Hall response of the triple-$Q$ phase even in samples approximately $1\,\mu\mathrm{m}$ wide.
Second, in the unitary-scattering regime, the propagation length of slow chiral edge states can reach approximately ten times the bulk mean free path owing to suppressed scattering into the bulk.
%Second, in the unitary-scattering regime, slow chiral edge states can have mean free paths much longer than those of bulk electrons.
These findings provide a microscopic foundation for interpreting boundary-induced transport and possible long-range coherent phenomena in microscale kagome devices.
%These findings provide a microscopic foundation for interpreting boundary-induced transport and possible long-range coherent phenomena in kagome microdevices.

\subsection*{Results}
\subsubsection*{Kagome-lattice model with single-$Q$ loop-current order}

\begin{figure*}[!tp]
\centering
\includegraphics[width=0.7\textwidth,height=0.57\textheight,keepaspectratio]{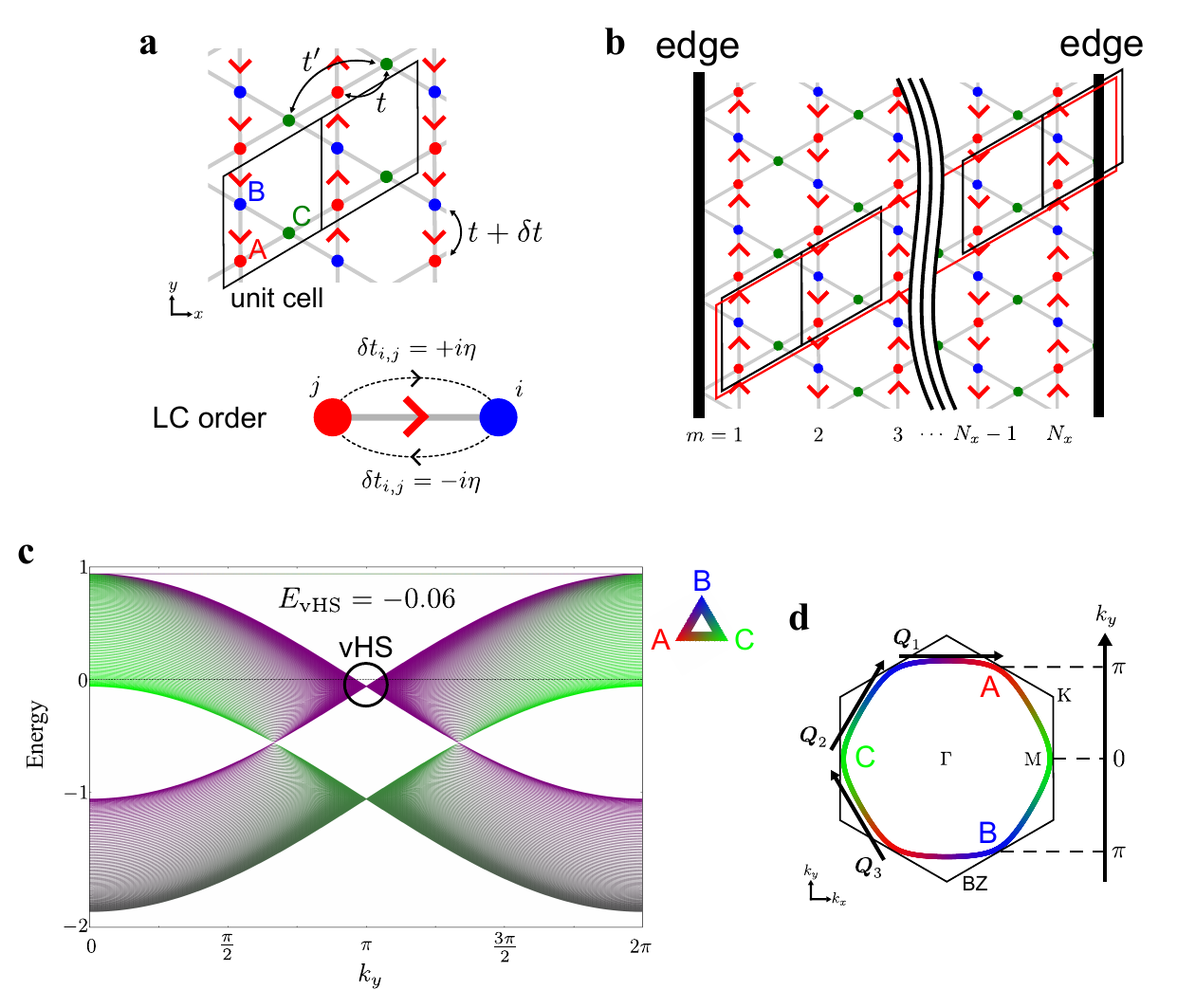}
\caption{{\bf Kagome-lattice model with flat edges and single-$Q$ loop-current order.} \ 
(a) Single-$Q$ LC configuration with $2\times1$ periodicity and its unit cell. For the direction $j\to i$ shown in the bond schematic below, we set $\delta t_{ij}=i\eta$, and for the opposite direction, $\delta t_{ji}=-i\eta$. (b) Kagome lattice with open boundaries in the $x$ direction and periodic boundaries in the $y$ direction. The red frame indicates the $3N_x$-site unit cell.
(c) Band structure without LC order ($\eta=0$). 
The number of unit cells across the width is $N_x=120$. The weights of sublattices A, B, and C are shown in red, blue, and green, respectively.
(d) Bulk Fermi surface for $\eta=0$, the sublattice component at each van Hove point, and their projection onto the $k_y$ direction.
}
\label{fig:1}
\end{figure*}

A triple-$Q$ configuration with $2\times2$ periodicity has been discussed as a leading candidate for the LC phase of the kagome metals $A\mathrm{V}_3\mathrm{Sb}_5$ ($A=\mathrm{K}$, Rb, Cs) \cite{Tazai2,ref3,ref4}. To demonstrate analytically the mechanism that generates chiral edge states, we primarily consider the single-$Q$ LC phase with $2\times1$ periodicity, which is shown in Fig.~\ref{fig:1}(a).
Its simple structure allows us to derive the analytical solutions for the edge dispersions. We also examine finite-width ribbons in the triple-$Q$ phase.

Figure~\ref{fig:1}(b) shows a kagome lattice model with open boundaries in the $x$ direction and periodic boundaries in the $y$ direction. The unit cell of the original kagome lattice consists of three sublattices, A, B, and C. Here, we denote the number of unit cells across the open boundaries by $N_x$. The periodicity in the $y$ direction conserves $k_y$, and the single-$Q$ ribbon Hamiltonian at each $k_y$ has dimension $3N_x$ per spin.
In terms of real hopping integrals and their imaginary modulations due to LC order, we write
\begin{equation}
\label{eq:main1}
\begin{aligned}
H={}&\sum_{ij,s}(t_{ij}+\delta t_{ij})c_{is}^{\dagger}c_{js}
-\mu\sum_{i,s}n_{is}.
\end{aligned}
\end{equation}
Here, $t_{ij}$ is a real hopping integral satisfying $t_{ji}=t_{ij}$. We introduce nearest-neighbor and next-nearest-neighbor components $t$ and $t'$ along the A--B, B--C, and C--A lines. 
We set $t=-0.5$ eV to reproduce the realistic bandwidth of CsV$_3$Sb$_5$.
Also, we set $t'=0$ in the main text and analyze the case $t'=0.08t$ in SM~A.
Hereafter, all energies are expressed in units of eV unless otherwise specified.
We also set $e=\hbar=k_{\rm B}=1$ unless otherwise noted, and the distance between the nearest V-V sites as $a_{0}=1$.

We introduce LC order parameter $\eta$ with wave vectors ${\bm Q}_m$ ($m=1,2,3$), which are shown in Fig. \ref{fig:1} (d) \cite{ref3,ref4,Tazai2,Shimura,Nakazawa-QPI}.
Figure~\ref{fig:1}(a) shows the single-${\bm Q}_1$ LC configuration between A and B sublattices. For an arrow $j\to i$, we set $\delta t_{ij}=i\eta$, and for the oppositely directed bond, $\delta t_{ji}=-i\eta$; the sign of $\eta$ specifies the LC direction. 
LC order is a modulation of the hopping integrals that breaks time-reversal symmetry. 
As a microscopic mechanism, the formation of LC order mediated by bond-order (BO) fluctuations has been proposed in Ref.~\cite{Tazai2}. A complementary microscopic mechanism for charge loop currents has also been developed using functional renormalization group methods \cite{TazaiPRB2021}.

\subsubsection*{Discovery of chiral edge states: even $N_x$}

Figure~\ref{fig:1}(c) shows the band structure of the kagome lattice model for $t'=0$ with flat edges at $\eta=0$.
Here, the $3N_x$ bands are obtained by projecting the bulk bands onto the $k_y$ direction parallel to the edges.
No edge-localized states appear at $\eta=0$.
For reference, the Fermi surface is shown in Fig.~\ref{fig:1}(d).
The three van Hove singularities (vHSs) at the M points are predominantly composed of the A, B, and C sublattices, respectively, reflecting the sublattice interference \cite{Kiesel2012,Kiesel2013,Kang2022,Wang2013}.
Here, we take the Fermi level $E_F$ at $n=0.89$ as the zero of energy for each value of $\eta$. 
With this convention, van Hove energy is $E_{\mathrm{vHS}}=-0.06$ eV at $\eta=0$. In the following, we also perform calculations in which $E_F$ is shifted away from this reference level.

Next, we introduce single-$Q$ LC order along the A--B lines with $\eta=0.05$ eV.
The LC order hybridizes vHS-A and vHS-B, while vHS-C remains unchanged; the associated band folding is illustrated in SM~A.
In the $t'=0$ model, the characteristic energies at $k_y=\pi$ are
\begin{equation}
E_{\pm}=E_{\mathrm{vHS}}\pm2|\eta|,
\qquad
E_0=E_{\mathrm{vHS}},
\end{equation}
where $E_0\approx-0.08$ for $\eta\approx0.05$.
Figures~\ref{fig:2}(a) and (b) show the resulting band structure for even $N_x$.
Importantly, edge-localized bands emerge within the hybridization gaps between the projected bulk bands, irrespective of the fact that the bulk remains metallic.
These branches originate from $E_{\pm}$ and $E_0$ at $k_y=\pi$ and are denoted by $E_{\pm}(k_y)$ and $E_0(k_y)$, respectively.
Among them, the $E_0(k_y)$ branch crosses the Fermi level and is particularly important for low-energy transport.
%KON
Note that the bulk-band hybridization gap in Figs. \ref{fig:2}(a) and (b) persists up to an angular deviation of $|\Delta\theta|\lesssim \pi/12$ between the edge direction and the AB direction.

To identify the edge states, we use the maximum site weight $w_\b(k_y)\equiv\max_{j}|u_{\b;j}(k_y)|^2$, where $u_{\b;j}(k_y)$ is the normalized Bloch wave function and $j=(m,\alpha)$ denotes the site index.
For extended bulk states, $w_\b(k_y)\sim O(1/N_x)$, whereas edge-localized states retain finite $w_\b(k_y)$ as $N_x\rightarrow\infty$.
The red branches in Figs.~\ref{fig:2}(a) and (b), together with their real-space probability distributions in Fig.~\ref{fig:2}(c),
demonstrate their strong localization near the open edges.
These states are predominantly composed of the A and B sublattices.

For even $N_x$, the edge dispersions satisfy $E_\nu(k_y)=E_\nu(2\pi-k_y)$ ($\nu=0,\pm$), while the localization edge depends on $k_y$.
For example, the states on the $E_0(k_y)$ branch at $k_y\approx1.16\pi$ and $0.84\pi$, highlighted by the dashed circles, are localized at the left and right edges, respectively, as shown in Fig.~\ref{fig:2}(c).
Their propagation directions are determined by the group velocities $v_y=dE_\nu/dk_y$.
Reversing $\eta$ switches the localization edge and propagation direction of the chiral edge states.
These characteristic features can be understood analytically using the edge-state construction described in Methods and SM~B.

Figure~\ref{fig:2}(d) shows the local density of states (LDOS) $N_j^{\rm e}(E_F)$ arising from the edge-localized band $E_0(k_y)$ at $E=E_F$.
For comparison, the contribution from the bulk bands, $N_j^{\rm b}(E_F)$, is also shown in Fig.~\ref{fig:2}(d).
We find that the chiral edge state makes a substantial contribution to the LDOS near the open edge.
Figure~\ref{fig:2}(e) compares $N_j^{\rm e}(E_F)$ and $N_j^{\rm b}(E_F)$ at the surface site $j=A_1$ as functions of $E$, corresponding to a doping-induced shift of the Fermi level.
For $E_F$ slightly above $E_0=-0.08$~eV, the edge contribution becomes dominant, $N_{A_1}^{\rm e}(E_F)\gg N_{A_1}^{\rm b}(E_F)$, owing to the small edge group velocity $v_{\rm edge}=|dE_0/dk_y|$.

We also find chiral edge states for $t'=0.08t$ (SM~A) and at armchair edges (SM~C).
In finite-width ribbons with $2\times2$ triple-$Q$ LC order, chiral branches with substantial edge weight cross the Fermi level (SM~D).

\subsubsection*{Long-range propagation via the slow edge mode mechanism}

\begin{figure*}[!tp]
\centering
\includegraphics[width=0.77\textwidth,height=0.64\textheight,keepaspectratio]{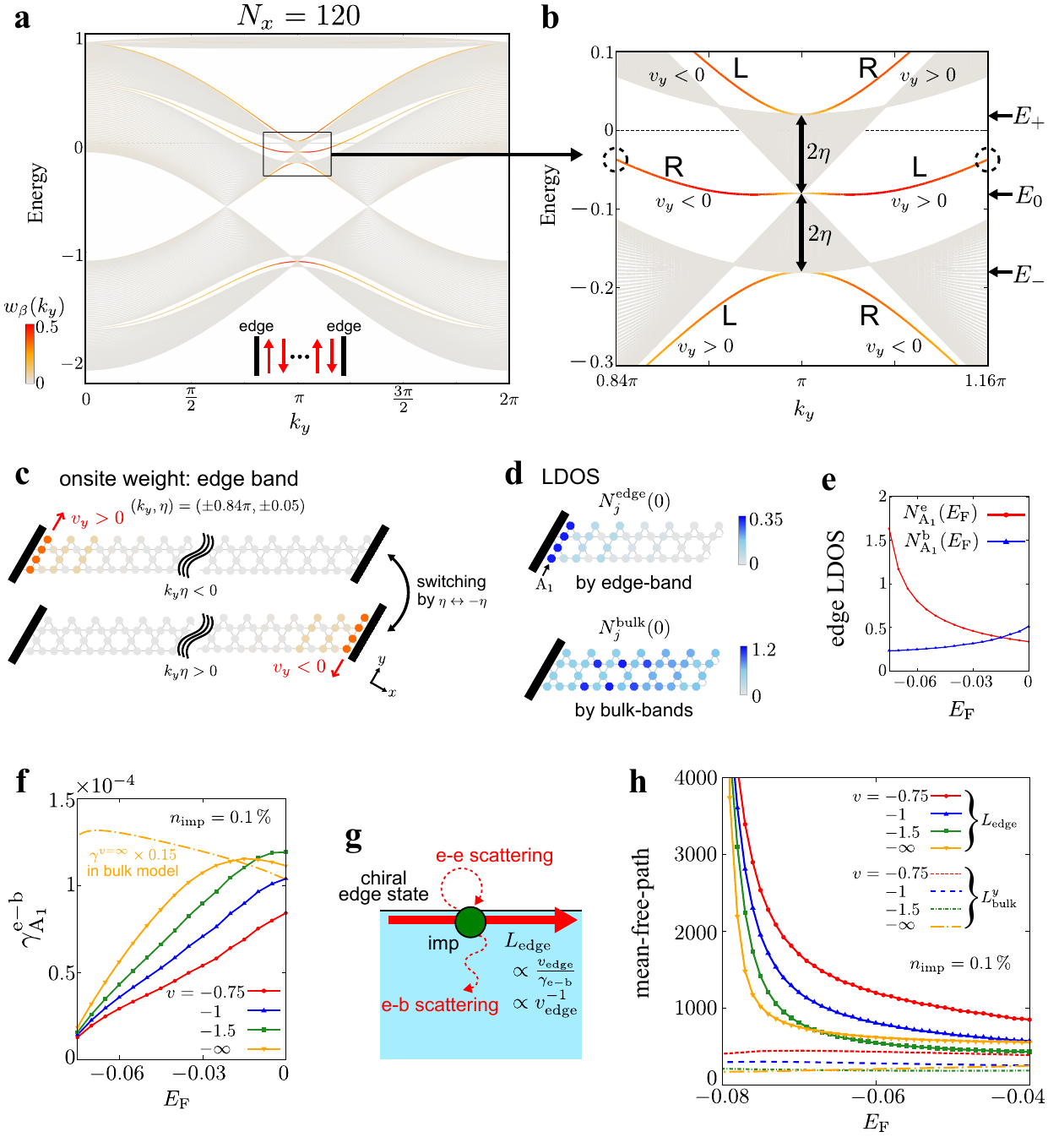}
\caption{{\bf Chiral edge states generated by loop currents (even $N_x$).} \  
(a) Band structure for $\eta=0.05\,\mathrm{eV}$ and $N_x=120$. The colors represent the maximum site probability of the Bloch function, $w_\b(k_y)$. 
(b) Enlarged view near the van Hove energy. 
%Edge-localized bands thread through the gaps between the projected bulk bands split by the hybridization of vHS-A and vHS-B. 
L and R indicate the position of the localized edge.
The edge dispersion $E_0(k_y)$ crosses the Fermi level. 
(c) Real-space weight of the edge band $E_0(k_y)$. 
(d) Edge and bulk contributions to the LDOS at the Fermi level, $N_j^{\rm e}(0)$ and $N_j^{\rm b}(0)$.
(e) $N^{\rm e}_{j}(E_F)$ and $N_j^{\rm b}(E_F)$ at the surface site $j=A_1$. 
Note that $N^{\rm e}_{A_1}(E_F)\propto 1/v_{\rm edge}$.
(f) Edge-to-bulk damping $\gamma_{A_1}^{\rm e-b}$ due to impurities at $A_1$.
(g) Intra-edge and edge-to-bulk scattering at a surface impurity.
(h) Edge propagation length $L_{\rm edge}$ (lines with symbols) and projected bulk mean free path $L_{\rm bulk}^y$ (lines without symbols), both in units of $a_0$. The calculation includes impurities at all sites.
Panels (f) and (h) compare $v=-0.75,-1.0,-1.5$~eV and the unitary limit at $n_{\rm imp}=0.1\%$.
Here, $L_{\rm edge}\sim 4000a_0$ ($1.1\,\mu\mathrm{m}$) can be realized.
%Here, we set $L_{\rm bulk}^y=a_0/n_{\rm imp}$.
}
\label{fig:2}
\end{figure*}

We examine impurity-limited propagation along the chiral edge state using a local $T$-matrix approach (Methods).
Because the relevant Fermi-level states on each edge propagate in only one direction, scattering within the same edge channel does not cause backscattering, whereas edge-to-bulk scattering limits propagation along the edge; see Fig.~\ref{fig:2}(g).
In the unitary regime, the enhanced LDOS of slow chiral edge modes reduces the magnitude of the impurity $T$ matrix and suppresses scattering into bulk states.
Figure~\ref{fig:2}(f) shows this suppression at the surface site $A_1$ as $E_F$ approaches $E_0$ from above.
Under the conditions specified in Methods, $\gamma_{A_1}^{\rm e-b}\propto v_{\rm edge}^2$.

The propagation length is $L_{\rm edge}=a_0v_{\rm edge}/\Gamma^{\rm e-b}$, where $\Gamma^{\rm e-b}=\sum_j\gamma_j^{\rm e-b}$ includes scattering from impurities at all sites across the ribbon.
If the dominant contributions to $\Gamma^{\rm e-b}$ share this quadratic velocity dependence, $L_{\rm edge}\propto1/v_{\rm edge}$.
Thus, slower chiral edge modes can propagate farther.
We refer to this as the \emph{slow edge mode mechanism}.
Figure~\ref{fig:2}(h) compares $L_{\rm edge}$ with $L_{\rm bulk}^y$, the bulk mean free path projected onto the $y$ axis parallel to the edge.
For $E_F$ slightly above $E_0=-0.08$, where single chiral edge-mode exists, $L_{\rm edge}$ greatly exceeds $L_{\rm bulk}^y$ despite the much smaller edge velocity.

\subsubsection*{Inversion-symmetry-breaking chiral edge states: odd $N_x$}

\begin{figure*}[!tp]
\centering
\includegraphics[width=0.7\textwidth,height=0.54\textheight,keepaspectratio]{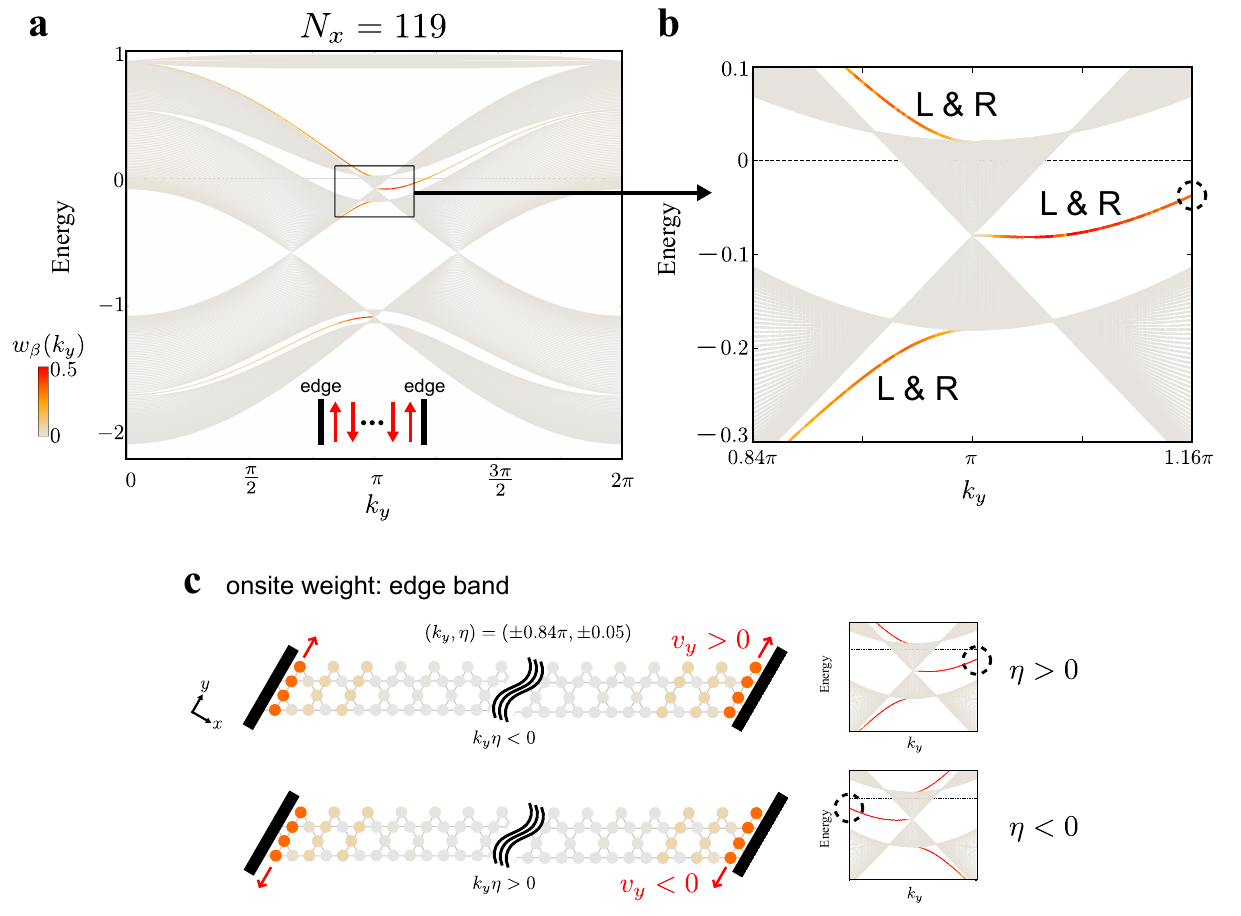}
\caption{{\bf Chiral edge states generated by loop currents (odd $N_x$).} \ 
(a) Band structure for $\eta=0.05\,\mathrm{eV}$ and $N_x=119$. The colors represent $w_\b(k_y)$. 
(b) Enlarged view near the van Hove energy. 
%Edge-localized bands thread through the gaps between the projected bulk bands split by the hybridization of vHS-A and vHS-B. 
As a consequence of the simultaneous breaking of spatial inversion symmetry and time-reversal symmetry, the edge bands are asymmetric between $k_y>\pi$ and $k_y<\pi$. The edge band $E_0(k_y)$, which originates from $E_{\rm vHS}$ at $k_y=\pi$, crosses the Fermi level. 
(c) Real-space density distributions corresponding to the edge band $E_0(k_y)$. Reversing the LC order reverses the propagation direction of the edge states.
}
\label{fig:3}
\end{figure*}

Next, we discuss the band structure for odd $N_x$ shown in Figs.~\ref{fig:3}(a) and \ref{fig:3}(b). 
In this case, spatial inversion symmetry and time-reversal symmetry are simultaneously broken. Reflecting this fact, the edge bands $E_{\pm}(k_y)$ and $E_0(k_y)$ are asymmetric between $k_y>\pi$ and $k_y<\pi$. For example, the localized band $E_0(k_y)$ exists only for $k_y>\pi$ and is absent for $k_y<\pi$.

Figure~\ref{fig:3}(c) shows the real-space distributions of the edge states corresponding to $E_0(k_y)$. For $\eta>0$, the localized states occur at $k_y>\pi$. For $\eta<0$, in contrast, the localized states occur at $k_y<\pi$. These asymmetric edge states for odd-$N_x$ give rise to nonreciprocal transport, as we will explain later.

\subsubsection*{Analytical solutions for chiral localized states}

To clarify the mechanism that generates the edge states, we solve the eigenvalue problem for a semi-infinite kagome lattice model using a decaying Bloch wave.
The six-site unit cells across the width are labeled by $l$, and the internal wave function is written as
\begin{equation}
\label{eq:main3}
{\hat\varphi}_l=\lambda^l{\hat\varphi}_0,\qquad |\lambda|<1.
\end{equation}
The corresponding amplitude localization length is $\xi=-2a_{\perp}/\ln|\lambda|$, where $a_{\perp}=\sqrt{3}a_0$.
Simultaneously imposing the interior eigenvalue equation and the open-boundary conditions determines the edge dispersion and its localization region.
The solutions explain the momentum-dependent selection of the localization edge and its reversal upon changing the sign of $\eta$ (Methods and SM~B).

For the central branch, we write $E_0(k_y)\approx E_0-aq^2+bq^4$, with $q=k_y-\pi$ and model-dependent coefficients $a$ and $b$.
The quadratic term describes the initial downward bending from $E_0$; higher-order terms are needed to determine the Fermi-level crossing.
Solving the reduced eigenvalue problem without a momentum expansion exactly reproduces the dispersions of the edge-localized bands shown in Fig.~\ref{fig:2}.
For $t'=0$, the central branch returns to $E_0$ at a momentum where destructive interference confines the state to the outermost A--B chain.
At this crossing, $v_{\rm edge}=|dE_0/dk_y|=|\eta|$, providing an exact example of a slow chiral edge mode (SM~B6).
The analytical procedure is summarized in Methods, with the full derivation given in SM~B.

\subsubsection*{Hall effect and orbital magnetization induced by antiparallel edge currents}

In the single-$Q$ LC phase, time reversal $\Theta$ is broken, but the bulk preserves the combined symmetry $S=\Theta T_a$, where the translation $T_a$ reverses the sign of the LC order.
This symmetry forces the bulk anomalous Hall conductivity $\sigma_{xy}$ and uniform orbital magnetization $M_{\rm orb}$ to vanish.
Open boundaries break $S$, allowing both responses in the ribbon.
In the triple-$Q$ phase, $S$ is already broken in the bulk, where both responses can be finite.

\begin{figure*}[!tp]
\centering
\includegraphics[width=0.7\textwidth,height=0.61\textheight,keepaspectratio]{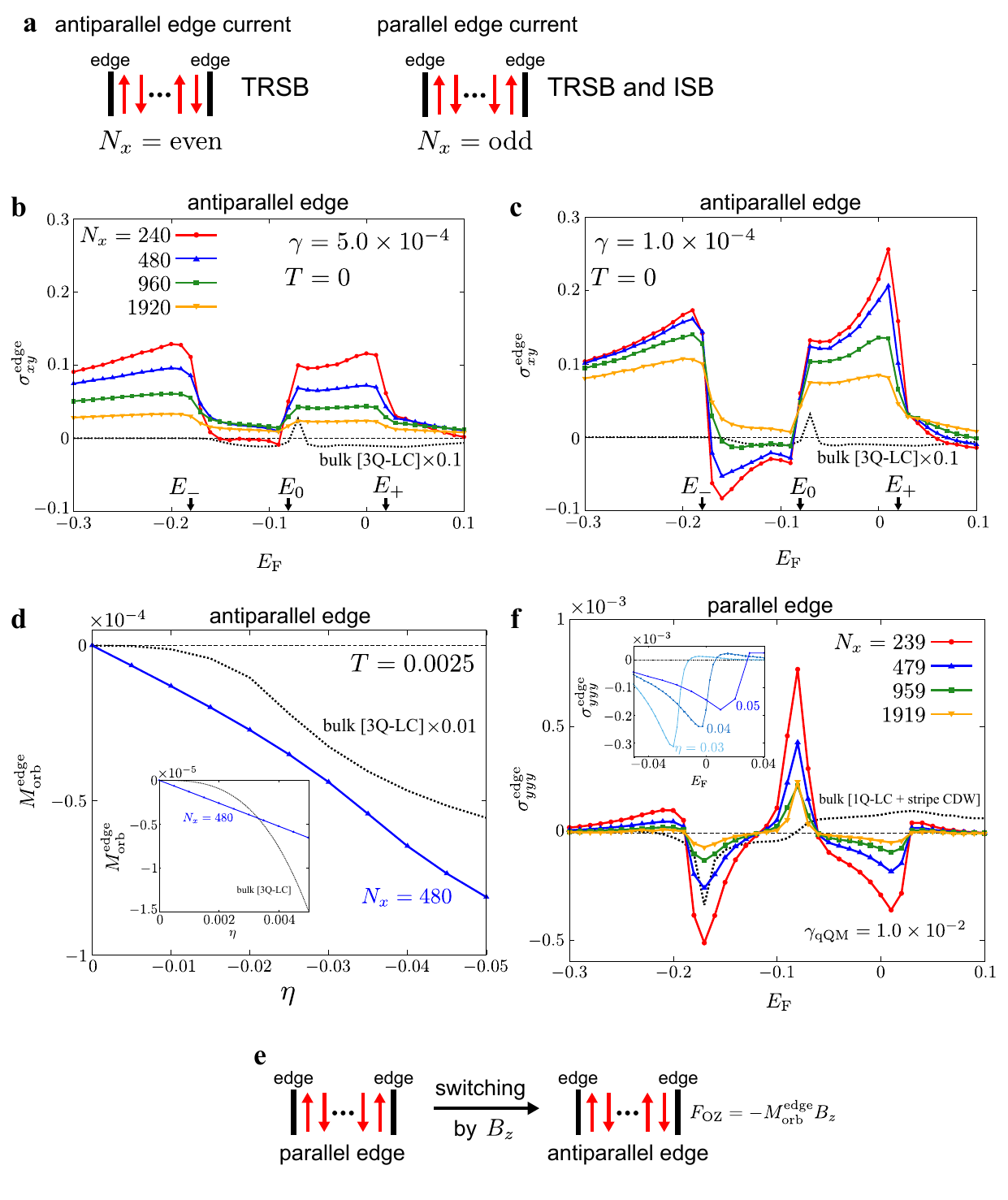}
\caption{{\bf Edge-induced Hall conductivity, orbital magnetization, and nonreciprocal conduction.} \ 
(a) Antiparallel (even $N_x$) and parallel (odd $N_x$) edge currents for perfectly alternating LC order.
(b,c) $\sigma_{xy}^{\rm edge}$ for even $N_x$ at (b) $\gamma=5\times10^{-4}$ and (c) $\gamma=1\times10^{-4}$.
Steps occur as $E_F$ crosses $E_-$, $E_0$, and $E_+$ [Fig.~\ref{fig:2}(b)].
At the smaller damping, the Hall response remains sizable even for $N_x=1920$.
(d) $M_{\rm orb}^{\rm edge}$ versus $\eta$ at $E_F=0$. The inset shows the small-$|\eta|$ regime.
(e) Proposed switching from parallel to antiparallel edge currents by the orbital Zeeman coupling $-M_{\rm orb}^{\rm edge}B_z$.
(f) Obtained $\sigma_{yyy}^{\rm edge}$ for $N_x$=odd.
In the present nonlinear Drude mechanism, $\sigma_{yyy}^{\rm edge}$ is proportional to $\gamma^{-2}$.
Here, we plot the results by setting $\gamma=1$.
%For the perfectly alternating LC configuration, the quantities $\sigma_{xy}$ and $M_{\mathrm{orb}}$ appear only when $N_x$=even, and $\sigma_{yyy}$ appears only when $N_x$=odd.
(Inset) $\sigma_{yyy}^{\rm edge}(E_F)$ for $0.03\le|\eta|\le0.05$ at $N_x=479$.
}
\label{fig:4}
\end{figure*}

Antiparallel edge currents give rise to finite $\sigma_{xy}$ and $M_{\mathrm{orb}}$, whereas parallel edge currents produce nonreciprocal longitudinal conduction $\sigma_{yyy}$.
For the perfectly alternating LC configuration, these cases correspond to even and odd $N_x$, respectively, as illustrated in Fig.~\ref{fig:4}(a).
In the present model, the typical band splitting near the Fermi level scales as $\Delta\approx 0.2\times N_x^{-1}$ and is of order $1\times10^{-4}$ for $N_x\sim2000$.
This energy scale is comparable to the quasiparticle damping rate $\gamma=1/2\tau$ in kagome metals \cite{Tazai-eMChA}.
In this regime, the conventional Berry-curvature formula for $\sigma_{xy}$ \cite{Nagaosa2010}, which is valid only in the clean limit $\gamma\rightarrow0$, is not appropriate.
We therefore employ the expression for $\sigma_{xy}$ derived in Ref.~\cite{Kontani-Yamada}, which is valid for finite $\gamma$.
The calculation procedure is summarized in Methods, and the explicit formulas for $\sigma_{xy}$, $M_{\rm orb}$, and $\sigma_{yyy}$ are given in SM~E.

We first study $\sigma_{xy}$ for $N_x$=even.
Figures~\ref{fig:4} (b) and (c) show the edge-induced $\sigma_{xy}^{\rm edge} \ (=-\sigma_{yx}^{\rm edge})$ for $N_x$=even in the single-$Q$ phase with $\eta=0.05$. 
Relative to the reference $E_F=0$, $E_F>0$ ($E_F<0$) corresponds to electron (hole) doping.
As shown in Fig.~\ref{fig:4} (b), $\sigma_{xy}^{\rm edge}$ at $\gamma=5\times10^{-4}$ is approximately proportional to $1/N_x$ for $N_x\le 1920$.
This behavior indicates the importance of the edge contribution.
Remarkably, $\sigma_{xy}^{\rm edge}$ is enlarged at $\gamma=1\times10^{-4}$, and its $N_x$-dependence becomes weaker as shown in Fig.~\ref{fig:4}(c).
Thus, the obtained edge-induced $\sigma_{xy}^{\rm edge}$ can be comparable to the bulk value of the triple-$Q$ LC phase.
Note that $N_x=1920$ corresponds to $0.9$ $\mu$m for $a_{0}=2.75\text{\AA}$.
%KON
Also, $\gamma=1\times10^{-3}$ eV corresponds to $\rho_{yy}\sim 2.5\mu\Omega{\rm cm}$ \cite{Tazai-eMChA}, which is a few times larger than the residual resistivity of high quality CVS samples.
Thus, the edge-induced Hall response can remain sizable in devices as wide as $1\,\mu\mathrm{m}$.

The steps in $\sigma_{xy}^{\rm edge}$ as $E_F$ crosses the edge-state energies $E_0$ and $E_\pm$ at the $M$ point link the Hall response to the edge dispersion [Figs.~\ref{fig:4}(b) and (c)].
In the present unit $e^2/\hbar=1$, $\sigma_{xy}$ is given by $(g_s/2\pi)Ch$ in a Chern insulator with Chern number $Ch$, where $g_s$ is the conduction spin degeneracy.
%Remarkably, $\sigma_{xy}$ in Fig.~\ref{fig:4}(c) far exceeds the quantized Hall conductivity $1/2\pi$ (in the unit $e^2/\hbar=1$) of a Chern insulator with Chern number $C=1$.
For $\gamma\gtrsim\Delta$, the two Fermi-sea terms nearly cancel in the ribbons studied here, and the Fermi-surface term dominates $\sigma_{xy}^{\rm edge}$ (SM~E).
Bulk-like states near the Fermi level contribute substantially to this term.
In this regime, $|\sigma_{xy}^{\rm edge}|$ generally increases as $\gamma$ decreases.

Figure~\ref{fig:4}(d) shows the edge-induced $M_{\rm orb}^{\rm edge}$ per V-site for $\eta=0.05$ and $T=0.0025$.
In this case, the obtained edge-induced $M_{\rm orb}^{\rm edge}$ at $N_x=480$ is of order $1/100$ of the bulk value in the triple-$Q$ LC phase, $M_{\rm orb}^{\rm 3Q-LC}$. 
However, the former is proportional to $\eta^1$, whereas the latter is proportional to $\eta^3$ \cite{Tazai3}; see the inset of Fig.~\ref{fig:4}(d). 
Thus, for $\eta=0.01$, the edge contribution becomes non-negligible in nanoscale devices.
%KON
For antiparallel edge currents, the two edges contribute with the same sign to the orbital magnetization.
A perpendicular field $B_z$ lowers the orbital Zeeman energy of the configuration whose net magnetization aligns with the field [Fig.~\ref{fig:4}(e)].
If the energy cost of forming kinks in the bulk LC order is small, even a weak $B_z$ could stabilize a macroscopically chiral state in a ribbon with imperfect edges.

%The edge-induced $M_{\rm orb}$ per V site is $M_{\rm orb}^{\rm edge}\sim M_{\rm orb}(\xi/N_x)$, where $\xi$ is the edge-state correlation length.
%The edge-induced $M_{\rm orb}$ per V site is $M_{\rm orb}^{\rm edge}\sim M_{\rm orb}(\xi/N_x)$, where $\xi$ is the edge-state localization length.
%Since $\xi\sim3$, $|M_{\rm orb}^{\rm edge}|$ can be much larger than $|M_{\rm orb}^{\rm 3Q-LC}|$.

\subsubsection*{Nonreciprocal conduction induced by parallel edge currents}

We have revealed the emergence of the edge-induced $\sigma_{xy}$ and $M_{\rm orb}$ for even-$N_x$. In contrast, for odd-$N_x$ with a perfectly alternating configuration, the contributions from the two edges cancel, and both quantities vanish. We now consider the nonlinear longitudinal conductivity in the $y$ direction:
\begin{equation*}
j_y=\sigma_{yy}E_y+\sigma_{yyy}E_y^2+O(E_y^3).
\end{equation*}
Here, $\sigma_{yyy}$ vanishes when the system possesses inversion symmetry. For odd $N_x$, however, inversion symmetry is lost, and $\sigma_{yyy}$ can therefore become finite.

Several intrinsic mechanisms can give rise to nonreciprocal conductivity. Here, we consider the nonlinear Drude mechanism, which appears in systems with broken time-reversal symmetry. In this mechanism, $\sigma_{yyy}$ is proportional to $\gamma^{-2}$ and therefore produces large nonreciprocal longitudinal conduction in good metals. This mechanism satisfies $\sigma_{yyy}\propto\gamma^{-2}\eta$, so reversing the LC order reverses the sign of $\sigma_{yyy}$. 
Here, we show the numerical results for $\gamma=1$.

The numerical results for the edge-induced $\sigma_{yyy}^{\rm edge}$ at $\gamma_{\rm qQM}=1\times10^{-2}$ are shown in Fig.~\ref{fig:4}(f). The results remain almost unchanged when $\gamma_{\rm qQM}$ is reduced to $1\times10^{-3}$, except near $E_F\approx-0.08$.
Here, $\sigma_{yyy}^{\rm edge} \propto -\gamma^{-2}\sum_{k_y,\,\b}\delta(\epsilon_{\b})v_{\b,y} dv_{\b,y}/dk_y$.
As explained in SM~E, $dv_{\b,y}/dk_y= {\tilde v}_{\b,yy}+2g_{\b,yy}$, where the first and second terms represent the intraband and interband contributions, respectively. 
The latter, $g_{\b,yy}$, is called the qQM term.
Importantly, it is verified that over 99\% of $\sigma_{yyy}^{\rm edge}$ for $-0.2<E_F<0$ in Fig.~\ref{fig:4}(f) originates from the qQM term.
Thus, the nonlinear conductivity induced by the flat edge bands in the LC phase is strongly enhanced by the qQM contribution.
Interestingly, the maximum value of $\sigma_{yyy}^{\rm edge}$ as a function of $E_F$ is nearly $\eta$-independent for $0.03\le|\eta|\le0.05$ as shown in the inset of Fig.~\ref{fig:4}(f), because the chiral edge-localized state is established for $|\eta|\gtrsim0.01$.

In the bulk LC phase, $\sigma_{yyy}$ vanishes because inversion symmetry is preserved.
Introducing a stripe CDW with period $2a_\perp$ or $4a_\perp$, as observed by STM, breaks inversion symmetry and can induce a giant eMChA conductivity $\sigma_{zzz,x}$ \cite{Tazai-eMChA}.
The microscopic origin of a period-four stripe CDW has also been studied theoretically \cite{Murata2026}. Here, we model the $2a_\perp$ stripe CDW by introducing an on-site potential of $+I$ ($-I$) on both the A and B sublattices along the $2m$-th ($2m+1$-th) AB line.
Figure~\ref{fig:4}(f) shows the obtained bulk $\sigma_{yyy}$ in proportion to $\eta I \gamma^{-2}$ for $I=0.01$ and $\gamma=1$.
Thus, the edge-induced $\sigma_{yyy}^{\rm edge}$ for $N_x\sim2000$ is comparable to the bulk component for $\eta I\sim5\times10^{-4} \ {\rm eV^2}$ .

%Importantly, the present edge-induced nonreciprocal transport emerges even in the absence of the stripe-CDW.

\subsubsection*{Edge-controlled responses in the presence of LC kinks}
%Discovery of kink-localized bands}

In the numerical calculations so far, we have assumed a configuration in which the single-$Q$ LC order alternates perfectly across the width. Denoting the unit cell across the width by $m$ and the LC order parameter on its A--B bond by $\delta t_{AB}(m)$, this configuration is
\begin{equation*}
\delta t_{AB}(2m)=-\delta t_{AB}(2m+1)=i\eta.
\end{equation*}
For this perfectly alternating configuration, the parity of $N_x$ determines the LC configurations at the two edges, giving rise to the differences between the Hall response and orbital magnetization on the one hand and the nonreciprocal response on the other. 
However, the edge LC configuration can be changed by introducing an internal kink.
We use this change to separate the effects of the edge-current configuration and the parity of $N_x$.
For a detailed discussion, see SM~F.

Specifically, we consider the configuration $\delta t_{AB}(m)=(-1)^m i\eta$ for $m\leq m_k$ and $\delta t_{AB}(m)=-(-1)^m i\eta$ for $m\geq m_k+1$.
We set $m_k=N_x/2 \ [(N_x+1)/2]$ when $N_x$ is even [odd].
This introduces a kink at $m=m_k$, $m_k+1$. 
For this configuration, we calculate the edge states and the three physical quantities $\sigma_{xy}^{\rm edge}$, $M_{\mathrm{orb}}^{\rm edge}$, and $\sigma_{yyy}^{\rm edge}$. As specific examples, we display $\sigma_{xy}^{\rm edge}$ in a system with a kink and $N_x$=odd in SM~F.

For antiparallel edge currents, $\sigma_{xy}^{\rm edge}$ for odd $N_x$ with a kink is nearly identical to that for even $N_x$ without a kink (SM~F).
For the configurations studied, the relative directions of the edge currents determine which responses dominate, with little additional effect from the internal kink.

%%%%%%%%%%%%%%%%%%%%%%%%%%%%%%%%%%%%%%%%
\subsection*{Discussion}

%The chiral edge states identified in this study originate from the circulation of electrons in the LC phase. Their physical origin differs from that of conventional chiral edge states in Chern insulators. 
%In the LC phase of kagome metals, edge-localized bands emerge within hybridization gaps between the projected bulk bands, without requiring a full bulk insulating gap.
%Edge states have been studied in kagome lattices with various edge terminations, spin-orbit coupling, and magnetic order \cite{Sekh2026}, as well as in magnetic kagome metals \cite{Howard2021,Yin2022} and topological superconductors \cite{ref6}. In contrast, we show that LC order generates switchable chiral electronic edge states in the normal metallic phase. These states appear at both flat and armchair edges.
%For flat edges, their characteristic energy dispersions and localization lengths can be understood analytically using the construction described in Methods and SM~B.

%KON
Our central finding is that LC order can generate switchable, spectrally isolated chiral edge states at the Fermi level while the bulk remains metallic.
Their physical origin differs from that of conventional chiral edge states in Chern insulators \cite{Haldane1988,Hatsugai1993}.
In the single-$Q$ LC phase, edge-localized bands emerge within hybridization gaps between the projected bulk bands, without requiring a full bulk insulating gap.
Edge states have been studied in kagome lattices with various edge terminations, spin-orbit coupling, and magnetic order \cite{Sekh2026}, as well as in magnetic kagome metals \cite{Howard2021,Yin2022} and topological superconductors \cite{ref6}.
The LC-induced chiral edge states identified here appear at both flat and armchair edges.
For flat edges in the single-$Q$ phase, their characteristic energy dispersions and localization lengths can be understood analytically using the construction described in Methods and SM~B.

%KON
In finite-width ribbons with $2\times2$ triple-$Q$ LC order, we find chiral branches with substantial edge weight. The difference between the ribbon and bulk Hall conductivities can be comparable to the bulk response itself (SM~D). Moreover, the GL result $\xi_{AB,x}<\xi_{BC,x}=\xi_{CA,x}$ (SM~G), obtained using the density-wave formalism \cite{DW_equation}, suggests the emergence of a locally single-$Q$-like LC configuration near a flat AB edge. Together, these results indicate that the present single-$Q$ analysis provides important insights into the edge physics of real kagome metals.

%KON
The distinct transport signatures of parallel and antiparallel edge currents could help identify LC domain configurations.
Antiparallel currents enhance $\sigma_{xy}^{\rm edge}$ and $M_{\mathrm{orb}}^{\rm edge}$, whereas parallel currents enhance $\sigma_{yyy}^{\rm edge}$.
These selection rules persist in the presence of an internal kink (SM~F).
In the single-$Q$ phase, the boundaries break $S=\Theta T_a$ and thereby allow a Hall response.
For $\gamma\gtrsim\Delta$, the Fermi-surface term dominates this response, with substantial contributions from bulk-like states near the Fermi level (SM~E).
The resulting $\sigma_{xy}^{\rm edge}$ can rival the bulk triple-$Q$ response even in devices $1\,\mu\mathrm{m}$ wide.
%Internal kinks have little effect on these responses.

%KON
Our results suggest several experimental tests.
Scanning tunnelling spectroscopy could detect the enhanced LDOS within a few nanometers of the sample edges.
Furthermore, the characteristic changes in $\sigma_{xy}$ as $E_F$ crosses $E_0$ and $E_\pm$, together with its dependence on sample width and quasiparticle damping, could help distinguish edge-induced and bulk Hall responses.
%Reversing the LC order switches the edge-state chirality, suggesting possible magnetic-field control of these boundary responses.

%KON
Finally, $E_0(k_y)$ is robust against surface potentials $V=\pm1$, unlike $E_\pm(k_y)$, and dominates the edge LDOS at $E_F$ (SM~H).
In the unitary limit, the slow edge mode mechanism suppresses edge-to-bulk scattering, yielding $L_{\rm edge}\gg L_{\rm bulk}^y$ for $E_F$ just above $E_0$ (Fig.~\ref{fig:2}(h)).
Coherent interlayer tunnelling between chiral edge states may contribute to the $h/e$-periodic magnetoresistance observed in CVS under an in-plane field \cite{ref5}.
The kink-localized states (SM~F) also motivate exploring chiral LC domain walls as channels for coherent interlayer transport \cite{Varma2026}.
Whether $B_z$ enhances such transport by selecting a macroscopic chirality remains open.
A quantitative theory requires accounting for interlayer coupling, magnetic fields, electron correlations and dephasing.
These edge and kink states may also be relevant to the superconducting diode effect and half-period Little--Parks oscillations.
Our findings provide a microscopic foundation for boundary-induced phenomena in the normal LC phase.

\subsection*{Methods}

\subsubsection*{Numerical and analytical edge-state calculations}

For the finite-width kagome lattice model with single-$Q$ LC, we diagonalize the Hamiltonian in Eq.~\eqref{eq:main1} at each momentum $k_y$ parallel to the edge.
The $\b$-th eigenvalue represents the band dispersion $E_{\beta}(k_y)$, and the corresponding normalized eigenvector is $u_{\beta;j}(k_y)$.
Edge localization is visualized by the electron density weight at site $j$, $w_{\beta;j}(k_y)=|u_{\beta;j}(k_y)|^2$, and is characterized by the maximum site weight, $w_{\beta}(k_y)=\max_j w_{\beta;j}(k_y)$.

For one spin component, the site-resolved LDOS is evaluated as
\[
  N_j(E)=\frac{1}{N_k}\sum_{k_y,\beta}
  |u_{\beta;j}(k_y)|^2\,
  \delta\!\left(E-E_{\beta}(k_y)\right),
\]
where $N_k$ is the number of momentum points.
%and $E_{\beta}(k_y)$ follows the energy convention specified in Results.
For the LDOS shown in Fig.~\ref{fig:2}(d,e), $N_j^{\rm e}$ denotes the contribution from the edge-localized branch $E_0(k_y)$ and $N_j^{\rm b}$ the contribution from the bulk bands.
% AUTHOR CHECK N1: Supply the actual momentum mesh and numerical treatment
% of the delta function (or energy broadening) used for Fig. 2(d,e).
% Confirm the per-spin LDOS convention used in the plotted data and T matrix.
% If additional edge branches contribute at the energies used, specify
% their inclusion in the total edge LDOS entering the T matrix.

For the analytical calculation, we use a six-site repeating unit accommodating the single-$Q$ LC order and impose the decaying Bloch form in Eq.~\eqref{eq:main3}.
For the termination illustrated in Fig.~\ref{fig:S2}, matching the interior and boundary equations sets $\varphi_{C'}=0$ and reduces the problem to five components.
The equation for the eliminated component determines the decay factor $\lambda$ from the eigenvector.
An eigenvalue represents an edge-localized state only when the boundary conditions and $|\lambda|<1$ are simultaneously satisfied; the decay direction is reversed for the opposite edge.
The unexpanded reduced eigenvalue problem determines the dispersion and localization away from $k_y=\pi$, whereas expansions near this momentum clarify their dependence on LC order.
The matrix elements, energy and hopping-sign conventions, decay factors, and localization lengths are given in SM~B.

\subsubsection*{Impurity scattering and propagation lengths}

Each V site across the ribbon hosts a local impurity of strength $v$ with probability $n_{\rm imp}$.
We illustrate the calculation for the surface site $A_1$.
For one spin component, the retarded single-impurity $T$ matrix at $j=A_1$ is
\[
\begin{gathered}
  T_{A_1}^{R}(E)=\frac{v}{1-vg_{A_1}^{R}(E)},\\[2pt]
  \operatorname{Im}g_{A_1}^{R}(E_F)
  =-\pi\left[N_{A_1}^{\rm e}(E_F)+N_{A_1}^{\rm b}(E_F)\right],
\end{gathered}
\]
where $g_{A_1}^{R}$ is the retarded local Green function at $j=A_1$.
Let $\beta_0$ denote the edge band crossing the Fermi level at $k_F$ and $w_{\beta_0;A_1}(k_F)=|u_{\beta_0;A_1}(k_F)|^2$ its weight at $j=A_1$.
To leading order in $n_{\rm imp}$, the contribution to the edge-band damping from impurities on $A_1$ is
\[
  \gamma_{A_1}=-n_{\rm imp}w_{\beta_0;A_1}(k_F)
  \operatorname{Im}T_{A_1}^{R}(E_F)
  =\gamma_{A_1}^{\rm e-e}+\gamma_{A_1}^{\rm e-b},
\]
with
\[
\begin{aligned}
  \gamma_{A_1}^{\rm e-e}
  &=n_{\rm imp}w_{\beta_0;A_1}(k_F)
    |T_{A_1}^{R}(E_F)|^2\pi N_{A_1}^{\rm e}(E_F),\\
  \gamma_{A_1}^{\rm e-b}
  &=n_{\rm imp}w_{\beta_0;A_1}(k_F)
    |T_{A_1}^{R}(E_F)|^2\pi N_{A_1}^{\rm b}(E_F).
\end{aligned}
\]
These expressions distinguish scattering within the chiral edge channel from scattering into bulk states.
The same expressions apply to any site $j$ upon replacing $A_1$ by $j$.
For the two equivalent surface sites, $\gamma_{B_1}^{\rm e-b}=\gamma_{A_1}^{\rm e-b}$.

The unitary regime is defined by $|v g_{A_1}^{R}(E_F)|\gg1$, for which $T_{A_1}^{R}\simeq-1/g_{A_1}^{R}$.
If the edge LDOS dominates the scattering denominator, namely, $N_{A_1}^{\rm e}\gg N_{A_1}^{\rm b}$ and $\pi N_{A_1}^{\rm e}\gg|\operatorname{Re}g_{A_1}^{R}|$, the edge-to-bulk damping reduces to
\[
  \gamma_{A_1}^{\rm e-b}\simeq
  \frac{n_{\rm imp}w_{\beta_0;A_1}(k_F)N_{A_1}^{\rm b}(E_F)}
       {\pi[N_{A_1}^{\rm e}(E_F)]^2}.
\]
For a single chiral branch, $N_{A_1}^{\rm e}(E_F)\propto1/v_{\rm edge}$ when the local wave-function weight varies slowly, where $v_{\rm edge}=|dE_0/dk_y|$ in the numerical convention of Results.
If the bulk LDOS also varies slowly, $\gamma_{A_1}^{\rm e-b}\propto v_{\rm edge}^2$.
In the numerical calculations, we retain both the real and imaginary parts of the local Green function at each site.
% AUTHOR CHECK I1: Confirm the edge-LDOS-dominated denominator and the
% slowly varying wave-function weight and bulk LDOS in the energy range
% used to discuss the scaling. These are stated as sufficient conditions,
% not as new numerical results established by this editorial revision.

We define $L_{\rm edge}$ as the mean distance travelled along the edge before elastic scattering into bulk states.
For the edge dispersion in Fig.~\ref{fig:2}, the dimensionless momentum is $K=2a_0 k_y^{\rm phys}$, denoted by $k_y$ in Results (SM~B). Since $v_{\rm edge}=|dE_0/dK|$, the physical edge speed is $2a_0v_{\rm edge}/\hbar$. Multiplying this speed by the mean escape time $\hbar/(2\Gamma^{\rm e-b})$ gives
\[
  L_{\rm edge}
  =\frac{2a_0 v_{\rm edge}}{2\Gamma^{\rm e-b}},
\]
where the total edge-to-bulk damping includes impurities at all sites across the ribbon,
\[
  \Gamma^{\rm e-b}=\sum_j\gamma_j^{\rm e-b}
  =2\gamma_{A_1}^{\rm e-b}
  +\sum_{j\notin\{A_1,B_1\}}\gamma_j^{\rm e-b}.
\]
The edge-state weight decays exponentially into the bulk, and impurities near the edge dominate the calculated damping.
Including impurities farther from the edge changes the magnitude of $L_{\rm edge}$ but preserves its enhancement near $E_0$.
This leakage-limited propagation length does not by itself determine the phase-coherence length.

For comparison, we evaluate the bulk mean free path projected onto the $y$ axis as a Fermi-surface average in the six-site bulk model,
\[
  \frac{L_{\rm bulk}^y}{a_0}=
  \frac{\displaystyle\sum_{\mathbf{k},\beta}
    \frac{|v^y_{\beta,\mathbf{k}}|}
         {2\gamma_{\beta,\mathbf{k}}}
    \delta\!\left(\epsilon_{\beta,\mathbf{k}}-E_F\right)}
       {\displaystyle\sum_{\mathbf{k},\beta}
    \delta\!\left(\epsilon_{\beta,\mathbf{k}}-E_F\right)},
\]
where $v^y_{\beta,\mathbf{k}}=\partial\epsilon_{\beta,\mathbf{k}}/\partial(a_0 k_y^{\rm phys})$. The corresponding physical velocity is $a_0 v^y_{\beta,\mathbf{k}}/\hbar$. We calculate the damping energy $\gamma_{\beta,\mathbf{k}}$ due to impurities on the V sites using the $T$-matrix approximation.

Figure~\ref{fig:2}(f) shows the contribution from $A_1$ alone, whereas Fig.~\ref{fig:2}(h) shows $L_{\rm edge}$ obtained from the full sum and $L_{\rm bulk}^y$ at $n_{\rm imp}=0.1\%$.

\subsubsection*{Transport coefficients and orbital magnetization}

We calculate the response functions using the full set of the eigenstates, including both edge and bulk states.
With the conventions specified in SM~E, the velocity operators are $\hat{v}_x=i[h,X]$ and $\hat{v}_y=\partial h/\partial k_y$, where $h$ is the Hamiltonian and $X$ is the position operator.
%The Bloch convention includes the intracell site coordinates.
%Conductivities are normalized to the ribbon area, and the conductivity sums include the spin degeneracy $g_s=2$; the orbital magnetization is reported per site.

The anomalous Hall conductivity $\s_{xy}$ is evaluated from the finite-damping Kubo--St\v{r}eda formula with a band-independent damping energy $\gamma>0$.
We retain the Fermi-surface term and both Fermi-sea terms and evaluate their contributions separately (SM~E).
The orbital magnetization is evaluated from the orbital-moment and Berry-curvature terms at the temperature specified in Results.
%The uniform damping used for these response calculations is not identified with the channel-resolved edge-to-bulk damping introduced above.

The longitudinal responses are calculated in the constant-relaxation-time approximation, with $\tau=\hbar/(2\gamma)$ and $j_y=\sigma_{yy}E_y+\sigma_{yyy}E_y^2+\cdots$, without an additional factor of $1/2$ in the definition of $\sigma_{yyy}$.
The band curvature entering the nonlinear Drude term is decomposed into the direct second-derivative and interband quasi-quantum-metric (qQM) contributions.
%The qQM term is regularized using the separate parameter $\gamma_{\rm qQM}$, whose values and numerical check are specified in Results and SM~E.
All response formulas and normalization conventions are given in SM~E.

%\clearpage

%\subsection*{Acknowledgements}
%\vspace{0.8\baselineskip}
%We are grateful to Philip J. W. Moll, Chunyu Guo, Jiaxin Yin, Chandra M. Varma, Ziqiang Wang, and Jun Zhao for stimulating discussions.

%\subsection*{Funding}
%\vspace{0.8\baselineskip}
%This study has been supported by Grants-in-Aid for Scientific Research from MEXT of Japan (JP24K00568, JP24K06938, JP22K14003), and by ``Correlated Design Science'' (JP25H01246 and JP25H01248) KAKENHI on Transformative Research Areas from JSPS of Japan.

%\subsection*{Author contributions}
%\vspace{0.8\baselineskip}
%S.N. executed the calculations in discussion with Y.M, Y.Y, R.T, and H.K., and all authors contributed to writing the paper. 

%\subsection*{Competing interests}
%\vspace{0.8\baselineskip}
%The authors declare that they have no competing interests.

%\section*{Additional information}
%\vspace{0.8\baselineskip}

% ===== Supplementary Information, appended to this single TeX file =====
\clearpage
\nobalance

\setcounter{figure}{0}
\setcounter{equation}{0}
\renewcommand{\thefigure}{S\arabic{figure}}
\renewcommand{\theequation}{S\arabic{equation}}
% Distinct hyperlinks for the reset supplementary counters.
\renewcommand{\theHfigure}{S\arabic{figure}}
\renewcommand{\theHequation}{S\arabic{equation}}

\twocolumn[{
\begin{center}
{\Large\bfseries Supplementary Information}\par\vspace{0.8em}
\parbox{.60\linewidth}{\centering\large\bfseries Long-Range Propagation and Anomalous Transport of Chiral Edge Modes in Kagome Metals
%Loop-Current-Driven Chiral Edge States and Edge-Induced Anomalous Transport in Kagome Metals
}\par\vspace{1em}
Seigo Nakazawa\textsuperscript{1}, 
Yuma Murata\textsuperscript{1},
Youichi Yamakawa\textsuperscript{1}, 
Rina Tazai\textsuperscript{2},
and Hiroshi Kontani\textsuperscript{1}\\[0.75em]
\textsuperscript{1}\textit{Department of Physics, Nagoya University, Nagoya 464-8602, Japan}\\
\textsuperscript{2}\textit{Center for Emergent Matter Science, RIKEN, Wako 351-0198, Japan}
\end{center}
\vspace{0.5em}
}]

\subsection*{Supplementary Note A. Edge states and the edge-induced Hall effect in the single-$Q$ LC model with $t'=0.08t$}

\begin{figure*}[!tp]
\centering
\includegraphics[width=0.658\textwidth,height=0.511\textheight,keepaspectratio]{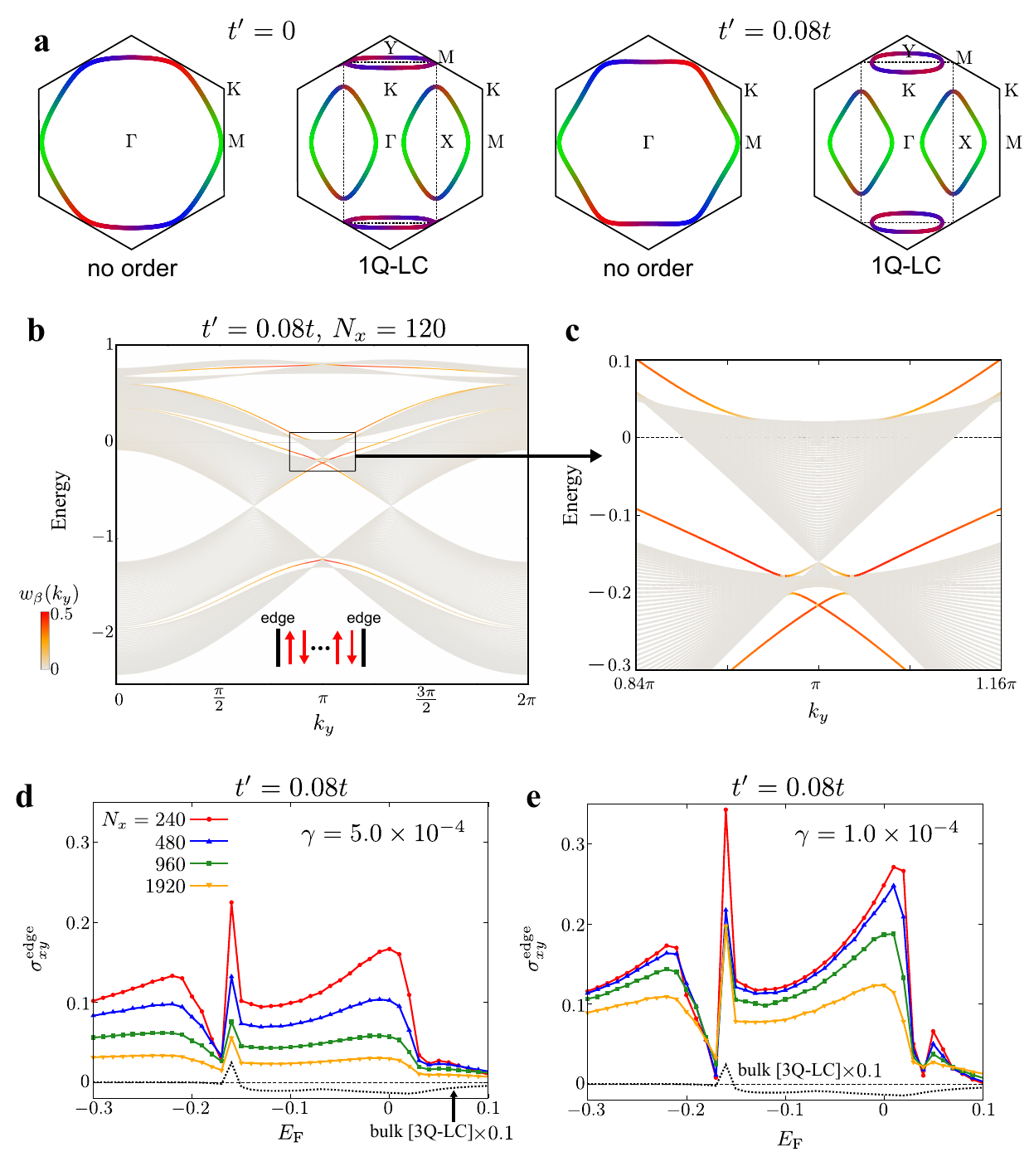}
\caption{{\bf Kagome-lattice model with $t'=0.08t$.} 
(a) Original Fermi surface and the folded Fermi surfaces by the 1Q-LC order, in the (left) $t'=0$ model and (right) $t'=0.08t$ model. 
(b) Band structure for $\eta=0.05\,\mathrm{eV}$ and $N_x=120$. The colors represent $w_\b(k_y)$. (c) Enlarged view near the van Hove energy. Edge-localized bands emerge within the gaps between the projected bulk bands split by the hybridization of vHS-A and vHS-B.
(d)(e) $E_F$ dependence of the Hall conductivity $\sigma_{xy}$ for (d) $\gamma=5\times10^{-4}$ and (e) $\gamma=1\times10^{-4}$. 
Its magnitude is comparable to that of $\sigma_{xy}$ for the $t'=0$ model in Fig.~4 of the main text.
}
\label{fig:S1}
\end{figure*}

In the kagome-lattice model analyzed in the main text, the nearest-neighbor hopping integral was set to $t=-0.5$ eV and the next-nearest-neighbor hopping integral to $t'=0$. However, a finite $t'$ is needed to reproduce the experimentally observed Fermi surface of CsV$_3$Sb$_5$. Here, we analyze a model with $t'=0.08t$, the value used in Ref.~[S1], and show that the conclusions of the main text remain valid. Figure~\ref{fig:S1}(a) shows the original Fermi surface and the folded Fermi surface by the 1Q-LC order in the (left) $t'=0$ model with $n=0.89$ and (right) $t'=0.08t$ model with $n=0.93$. 
Here, $n$ is electron number per V site.
In both models, the relation $E_F=E_{\rm vHS}+0.06$eV is satisfied.
Introducing single-$Q$ LC order $\eta$ along the $AB$ direction in this model hybridizes vHS-A and vHS-B, yielding the folded Fermi surface.

Hereafter, all energies are expressed in units of eV unless otherwise specified.
We also set $e=\hbar=k_{\rm B}=1$ unless otherwise noted, and the distance between the nearest V-V sites as $a_{0}=1$.

Next, we solve the Schr\"odinger equation for the model with edges along the $AB$ direction, as in Fig.~1 of the main text. Figure~\ref{fig:S1}(b) shows the band dispersion obtained for $N_x=120$ and $\eta=0.05$. The band colors represent the maximum site weight of each eigenstate. 
Using the normalized Bloch wave function $u_{\b;j}(k_y)$, the electron density on the $\beta$th band at each site and its maximum are given, respectively, by $w_{\b;j}(k_y)=|u_{\b;j}(k_y)|^2$ and $w_\b(k_y)\equiv\max_{j}w_{\b;j}(k_y)$. Here, $j=(m,\alpha)$, where $m=1,\ldots,N_x$ is the unit-cell index across the width, and $\alpha=A,B,C$ is the sublattice index. The red branches in Fig.~\ref{fig:S1}(b) have a large maximum site weight near the edge; $w_\b(k_y)\sim O(1)$.
The edge branches of interest consist mainly of the $A$ and $B$ sublattices. 
The resulting edge and bulk states are qualitatively the same as those for $t'=0$ in Fig.~2 of the main text. These results confirm that chiral edge states remain robust when a realistic next-nearest-neighbor hopping integral $t'$ is introduced.

Figures~\ref{fig:S1}(d) and (e) plot the obtained $E_F$ dependence of $\sigma_{xy}$ for (d) $\gamma=5\times10^{-4}$ and (e) $\gamma=1\times10^{-4}$. 
The obtained results are qualitatively similar to those for $t'=0$ in Fig.~4 of the main text.

\subsection*{Supplementary Note B. Analytical solutions for edge states in the single-$Q$ LC ordered phase}

In this paper, we numerically analyzed a finite-width kagome lattice with single-$Q$ loop-current (LC) order of period $2\times1$ and demonstrated the emergence of chiral localized edge states. In this section, we apply decaying Bloch-wave states to a semi-infinite tight-binding model with an edge and derive analytical solutions for the dispersions and localization lengths corresponding to $E_0(k_y)$ and $E_{\pm}(k_y)$. We further show analytically that the edge at which the localized states appear switches depending on the momentum near $k_y=\pi$ and the sign of the LC order parameter.

\subsubsection*{\texorpdfstring{B1. Repeating unit and wave-function conventions}{B1. Repeating unit and wave-function conventions}}

\begin{figure}[!htbp]
\centering
\includegraphics[width=\linewidth]{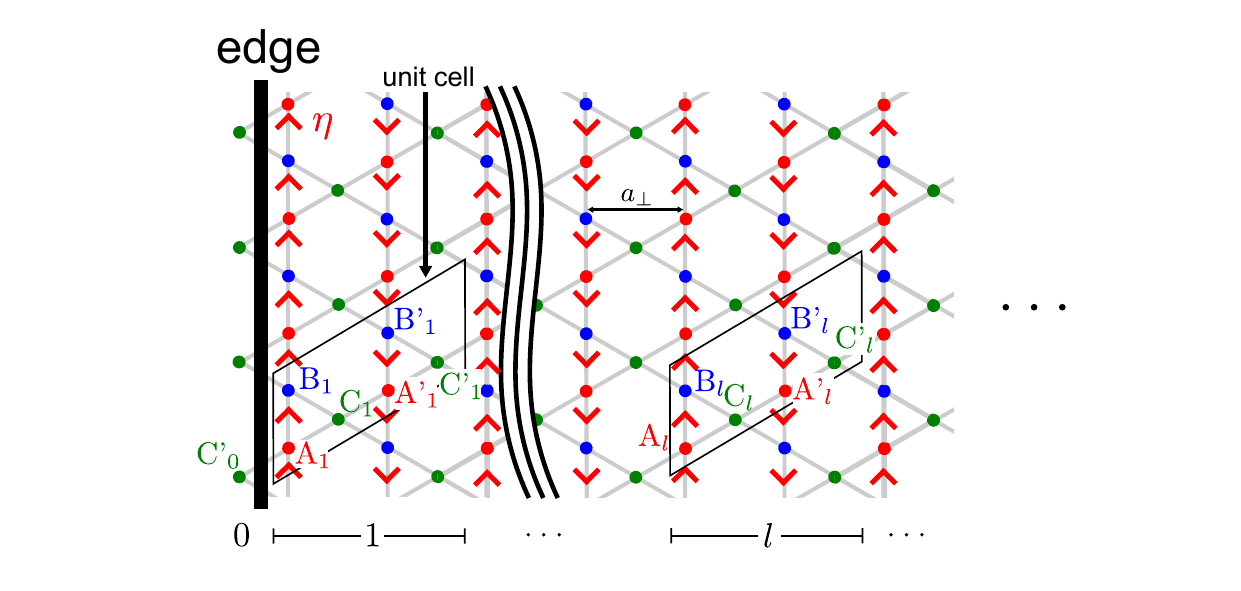}
\caption{{\bf Semi-infinite kagome lattice with single-$Q$ LC order and its repeating unit.} \  The red arrows indicate the LC order $\eta$, which reverse between neighboring vertical chains. The black parallelogram is the six-site repeating unit of the bulk. The analytical labels $A$, $B$, and $C$ (and their primed counterparts) correspond to the red, blue, and green sites, respectively. 
The numbers $l=1,2,\ldots$ below the figure label the index of the $2\times1$ unit cell, each comprising two vertical A-B lines. 
The distance $a_{\perp}$ is the separation across the width between neighboring vertical chains.}
\label{fig:S2}
\end{figure}

We consider the configuration in Fig.~\ref{fig:S2}, in which the LC direction alternates between neighboring vertical chains. The real nearest-neighbor hopping is $-t$ ($t>0$), the imaginary modulation due to the LC is $\pm i\eta$, and the next-nearest-neighbor hopping is $t'=0$. 
The $2\times1$ unit cell accommodating the 1Q-LC order contains six sites, $(A,B,C,A',B',C')$.
The unit cells are indexed by $l=1,2,\ldots$, starting from the left edge.
Here, the spacing between adjacent AB lines is $a_{\perp}=\sqrt{3}a_{0}$.

The lattice period parallel to the edge is $a_{\parallel}=2a_0$. We define $K=k_y^{\rm phys}a_{\parallel}$ and $q=K-\pi$, where $k_y^{\rm phys}$ is the physical wave vector along the edge. In Fig.~\ref{fig:2}, $k_y$ denotes $K$. We also define $\epsilon=E-E_{\rm vHS}$ relative to the van Hove energy in the absence of LC order. Thus, $\epsilon=0$ in this section differs from the Fermi level $E_F=0$ in the main text.

\subsubsection*{\texorpdfstring{B2. Open boundary conditions and the reduced eigenvalue problem}{B2. Open boundary conditions and the reduced eigenvalue problem}}

Let $\Phi_l$ be the six-component wave function in each repeating unit. We write a solution decaying from the left edge into the interior as
\begin{equation}
\label{eq:SB1}
\begin{gathered}
\psi_{X,l}=\lambda^{l-1}\varphi_X,\qquad |\lambda|<1,\\
X={\rm A,B,C,A',B',C'}.
\end{gathered}
\end{equation}
This is the same decaying Bloch wave as in Eq.~(3) of the main text, differing only in the origin of the repeating-unit index. At the $a$ and $b$ sites on the left edge, there is no hopping from the $C'_0$ site outside the system. Comparing the eigenvalue equations in the interior and at the edge gives $\varphi_{C'}=0$ for this solution with a single decay factor. We collect the remaining five components into $\chi=(\varphi_{\rm A},\varphi_{\rm B},\varphi_{\rm C},\varphi_{\rm A'},\varphi_{\rm B'})^T$.

We introduce the following shorthand notation:
\begin{equation}
\label{eq:SB2}
\begin{aligned}
F^+&=t\cos\frac K2+\eta\sin\frac K2,\\
F^-&=t\cos\frac K2-\eta\sin\frac K2,\qquad z=e^{iK/2}.
\end{aligned}
\end{equation}

The five equations in the interior can be written as $H_5(K)\chi=\epsilon\chi$, where
\begingroup\small
\begin{equation}
\label{eq:SB3}
\setlength{\arraycolsep}{1.5pt}
H_5(K)=\begin{pmatrix}
0 & -2F^+z & -t & 0 & 0 \\
-2F^+z^{-1} & 0 & -t & 0 & 0 \\
-t & -t & 0 & -t & -tz^2 \\
0 & 0 & -t & 0 & -2F^-z \\
0 & 0 & -tz^{-2} & -2F^-z^{-1} & 0
\end{pmatrix} .
\end{equation}
\endgroup
The equation for the eliminated $C'$ component remains as a condition determining the decay factor. Namely, from
\begin{equation}
\label{eq:SB4}
\lambda(\varphi_{\rm A}+z^2\varphi_{\rm B})+\varphi_{\rm A'}+\varphi_{\rm B'}=0 ,
\end{equation}
we obtain, when the denominator is nonzero,
\begin{equation}
\label{eq:SB5}
\lambda=-\frac{\varphi_{\rm A'}+\varphi_{\rm B'}}{\varphi_{\rm A}+z^2\varphi_{\rm B}} .
\end{equation}
Thus, the dispersion can be obtained from the five-component eigenvalue problem, and the localization condition can be tested by substituting its eigenvector into Eq.~\eqref{eq:SB5}. Obtaining an eigenvalue alone does not establish an edge state; the condition $|\lambda|<1$ must also be satisfied. At points where the denominator of Eq.~\eqref{eq:SB5} vanishes, the condition must be examined using Eq.~\eqref{eq:SB4}, before the division is performed.

\subsubsection*{\texorpdfstring{B3. Dispersions of the three low-energy branches}{B3. Dispersions of the three low-energy branches}}

We first consider $K=\pi$. In this case, $F^+=\eta$ and $F^-=-\eta$, and the eigenvalues of the five-component problem are $\epsilon=0,\pm2\eta,\pm2\sqrt{t^2+\eta^2}$. In the following, we take $\eta>0$ and focus on $\epsilon_0=0$ and $\epsilon_{\pm}=\pm2\eta$, corresponding to the three branches in the main text. Their decay factors are
\begin{equation}
\label{eq:SB6}
\lambda_0(\pi)=-1,\qquad\lambda_{\pm}(\pi)=1 .
\end{equation}
Therefore, exactly at $K=\pi$, all three satisfy $|\lambda|=1$ and do not decay across the width. This point is the starting point of the edge branches, rather than an edge state with a finite localization length.

Next, we set $K=\pi+q$ and expand the reduced Hamiltonian in $q$. The first-order energy correction vanishes for all three branches. The second-order correction is obtained from the expectation value of the second-order term in the Hamiltonian and from mixing with other eigenstates through the first-order term. The leading dispersions are then
\begin{equation}
\label{eq:SB7}
\epsilon_+(q)=2\eta+\left[\frac{t}{2}+\frac{t^2-5\eta^2}{4\eta}\right]q^2+O(q^3) ,
\end{equation}
\begin{equation}
\label{eq:SB8}
\epsilon_0(q)=-\frac{t^3}{2(t^2+\eta^2)}q^2+O(q^3) ,
\end{equation}
\begin{equation}
\label{eq:SB9}
\epsilon_-(q)=-2\eta+\left[\frac{t}{2}+\frac{-t^2+5\eta^2}{4\eta}\right]q^2+O(q^3) .
\end{equation}

The energy convention of the main text is recovered through $E_j(q)=E_{\rm vHS}+\epsilon_j(q)$. The upper and lower branches extend from the energies split by $\pm2\eta$ owing to LC order, whereas the central branch extends from $E_{\rm vHS}$. The quadratic coefficient of the central branch is negative, with magnitude $t^3/[2(t^2+\eta^2)]$. Since $|t|\gg|\eta|$ here, Eqs.~\eqref{eq:SB7}--\eqref{eq:SB9} can be simplified further.

Combining these dispersions with the localization conditions obtained in the next subsection identifies the edge branches in Fig.~2 of the main text that pass between the projected bulk bands split by vHS hybridization. The above expressions are expansions near $q=0$; for the dispersion over a broad momentum range, we use the unexpanded eigenvalue problem in Eq.~\eqref{eq:SB3}.

\subsubsection*{\texorpdfstring{B4. Decay factors and selection of the localization edge}{B4. Decay factors and selection of the localization edge}}

Substituting the first-order corrections to the eigenvectors into Eq.~\eqref{eq:SB5} gives the decay factors
\begin{equation}
\label{eq:SB10}
\lambda_{\pm}=1+\left(\frac{t^2-2\eta^2}{\eta t}-i\right)q+O(q^2) ,
\end{equation}
\begin{equation}
\label{eq:SB11}
\lambda_0=-1+\left(\frac{t}{\eta}+i\right)q+O(q^2) .
\end{equation}

Their phases describe oscillations of the wave functions across the width, whereas localization is determined by their absolute values. To first order, these are
\begin{equation}
\label{eq:SB12}
|\lambda_{\pm}|=1+\frac{t^2-2\eta^2}{\eta t}q+O(q^2) ,
\end{equation}
\begin{equation}
\label{eq:SB13}
|\lambda_0|=1-\frac{t}{\eta}q+O(q^2) .
\end{equation}
For weak LC order, $0<\eta\ll t$, the central branch satisfies $|\lambda_0|<1$ for $q>0$ and is localized at the left edge. In contrast, the upper and lower branches are localized at the left edge for $q<0$. Even at the same momentum, the central branch and the upper and lower branches are localized at different edges.

For the corresponding right edge, we rewrite the decaying solution in terms of the distance measured inward from the right edge. A solution with $|\lambda|>1$ in the left-to-right convention of this section has $|\lambda^{-1}|<1$ when viewed from the right edge. Thus, the $q<0$ part of the central branch is localized at the right edge. This correspondence assumes the edge termination considered in Fig.~\ref{fig:S2}. For a different termination, the appropriate open boundary conditions must be imposed anew (Supplementary Note~C).

To the order considered above, the central-branch dispersion is unchanged upon reversing the sign of $q$, but its slope and localization edge are reversed. In the vicinity described by Eq.~\eqref{eq:SB8}, the portion with $\partial E_0/\partial q<0$ appears at the left edge, whereas that with $\partial E_0/\partial q>0$ appears at the right edge, giving oppositely directed propagation at the two opposing edges. Furthermore, reversing the LC order, $\eta\to-\eta$, reverses the first-order term in Eq.~\eqref{eq:SB13}, thereby switching the correspondence between momentum and localization edge, and hence the propagation direction at each edge. This characterizes the chiral edge states of the central branch.

The localization test based on Eqs.~\eqref{eq:SB10}--\eqref{eq:SB13} is valid where the correction terms are small. For weak LC order, $|q|\ll|\eta|/t$ provides an estimate of this regime. As $\eta$ approaches zero, the validity range of this expansion also shrinks. Thus, the state without LC order cannot be discussed by taking the limit $\eta\to0$ at fixed $q$.

\subsubsection*{\texorpdfstring{B5. Localization length and correspondence with the dispersion in the main text}{B5. Localization length and correspondence with the dispersion in the main text}}

Apart from finite offsets due to the site positions within a repeating unit, the distance from the edge is $x=(l-1)2a_{\perp}$. In the following, we choose $\lambda$ in the direction of decay from each edge into the interior, using $\lambda^{-1}$ from the preceding subsection at the right edge. Defining the localization length $\xi$ of the wave-function amplitude with the same convention as in the main text gives
\begin{equation}
\label{eq:SB14}
\begin{gathered}
\xi=-2\frac{a_{\perp}}{\ln|\lambda|},\\
|\psi(x)|\propto e^{-x/\xi},\qquad |\psi(x)|^2\propto e^{-2x/\xi},
\end{gathered}
\end{equation}
which diverges as $|\lambda|\to1$. For the central branch, approaching its starting point from the localized side, $\eta q>0$, gives
\begin{equation}
\label{eq:SB15}
\frac{\xi_0}{2a_{\perp}}\approx\frac{|\eta|}{t|q|},\qquad0<|q|\ll|\eta|/t .
\end{equation}

Thus, the short localization lengths of only a few sites found in Fig.~2 of the main text characterize the momentum region of interest away from the starting point. Their quantitative values are obtained by substituting the decay factors determined from the unexpanded eigenvalue problem and Eq.~\eqref{eq:SB4} into Eq.~\eqref{eq:SB14}, and are compared with the real-space distributions of the numerical wave functions.

The correspondence between the quartic dispersion of the central branch used in the main text and the quadratic coefficient in Eq.~\eqref{eq:SB8} is
\begin{equation}
\label{eq:SB16}
\begin{gathered}
E_0(q)\approx E_{\rm vHS}-aq^2+bq^4,\\
a=\frac{t^3}{2(t^2+\eta^2)}.
\end{gathered}
\end{equation}
The momentum $q_F$ at which the branch crosses the Fermi level is determined by simultaneously satisfying
\begin{equation}
\label{eq:SB17}
E_0(q_F)=E_F,\qquad |\lambda_0(q_F)|<1 .
\end{equation}

Equation~\eqref{eq:SB17} gives the conditions for the left edge; for the right edge, the decay factor in the opposite direction is used. The quadratic term alone describes only the downward bending below $E_{\rm vHS}$. Therefore, to determine the crossing with $E_F=0$ in the main text, one needs either a valid approximation including the quartic term or the full unexpanded dispersion.

The existence region of the edge states is determined by tracking the dispersion and the decay factor simultaneously. Comparing the presence or absence of overlap with the projected bulk spectrum with Fig.~2 then confirms that the localized branch is separated from the bulk over a broad momentum range and remains near the Fermi level. Establishing the correspondence among the dispersion shape, localization condition, and short localization length provides a microscopic identification of the chiral edge states presented in the main text.

\subsubsection*{B6. An exact edge state confined to the outermost chain}

For the flat left edge with $t'=0$ and $\eta\ne0$, the unexpanded
Hamiltonian in Eq.~\eqref{eq:SB3} has a particularly simple solution at
\[
 K_\star=\pi+2\arctan(\eta/t),\qquad F^+(K_\star)=0 .
\]
At $K_\star$, the A--B matrix element on the outermost chain vanishes.
Opposite amplitudes on $A_1$ and $B_1$ cancel the hopping to the adjacent C site.
Equations~\eqref{eq:SB3} and \eqref{eq:SB4} then give
\[
\begin{gathered}
 \chi_\star=\frac{1}{\sqrt{2}}(1,-1,0,0,0)^T,\\[2pt]
 \epsilon_0(K_\star)=0,\qquad \lambda_0(K_\star)=0 .
\end{gathered}
\]
Thus, the state is confined to the outermost A--B chain at $K_\star$,
whereas the state at $K=\pi$ has the same energy and $|\lambda_0|=1$.
By the Hellmann--Feynman theorem,
\[
\begin{aligned}
 \left.\frac{d\epsilon_0}{dK}\right|_{K_\star}
 &=\chi_\star^\dagger\left.\frac{\partial H_5}{\partial K}
 \right|_{K_\star}\chi_\star
\\
 &=2\cos(K_\star/2)\left.\frac{dF^+}{dK}\right|_{K_\star}
 =\eta .
\end{aligned}
\]
Reversing $\eta$ therefore reverses the propagation direction at the left edge.
The state has weight $1/2$ on each of $A_1$ and $B_1$, so this crossing
contributes $1/(4\pi|\eta|)$ to the LDOS per spin at either site.
For $|\eta|\ll t$, the small velocity and large surface LDOS illustrate
the microscopic origin of the slow edge mode mechanism.

\subsection*{Supplementary Note C. Edge states at armchair edges}

\begin{figure*}[!tp]
\centering
\includegraphics[width=0.658\textwidth,height=0.511\textheight,keepaspectratio]{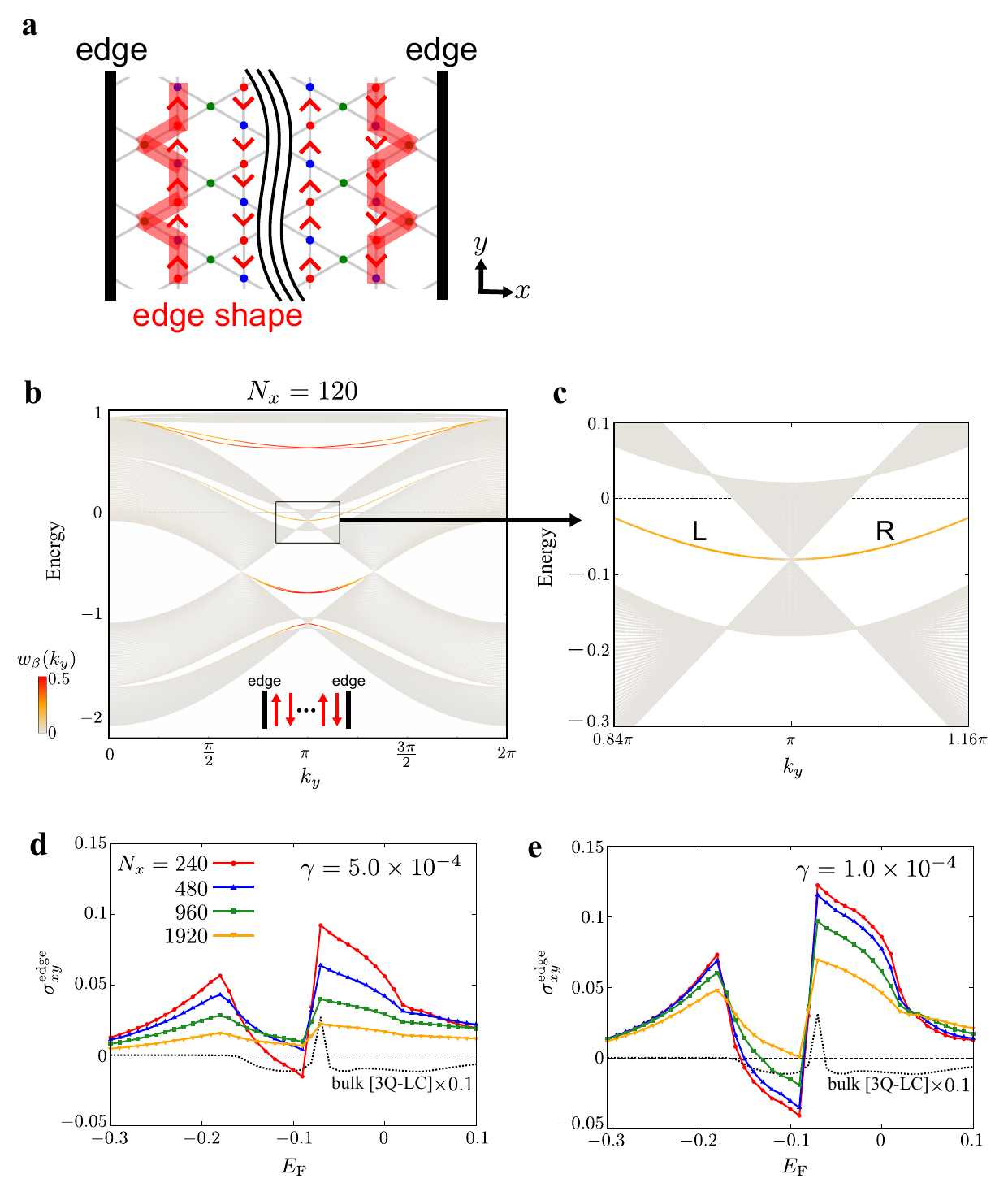}
\caption{{\bf Kagome-lattice model with armchair edges.} \  
(a) Kagome-lattice model with armchair edges. (b) Band structure for $\eta=0.05\,\mathrm{eV}$ and $N_x=120$. The colors represent $w_\b(k_y)$. (c) Enlarged view near the van Hove energy. Edge-localized bands emerge within the gaps between the projected bulk bands split by the hybridization of vHS-A and vHS-B. 
(d)(e) $E_F$ dependence of the Hall conductivity $\sigma_{xy}$ for (d) $\gamma=5\times10^{-4}$ and (e) $\gamma=1\times10^{-4}$. 
Its magnitude is comparable to that of $\sigma_{xy}$ in the model with flat edges, which is shown in Fig.~4 of the main text.}
\label{fig:S3}
\end{figure*}

In the main text, we theoretically analyzed a model with flat edges parallel to the $AB$ line. Here, we construct the armchair edges shown in Fig.~\ref{fig:S3}(a) by adding the $C$ sublattice to the flat edges, and examine the effects of this change in termination on the electronic states and physical quantities. We show that this termination also yields LC-induced edge states similar to those at flat edges.

Figure~\ref{fig:S3}(b) shows the band dispersion and the maximum site weight $w_\b(k_y)$ of the Bloch wave functions for $N_x=120$. An enlarged view is shown in Fig.~\ref{fig:S3}(c).
The red bands with $w_\b(k_y)\sim O(1)$ represent edge-localized bands and correspond to the localized band $E_0(k_y)$ for the flat edges in Fig.~2 of the main text. The localized bands $E_{\pm}(k_y)$ that appear for flat edges are absent at armchair edges.

Figures~\ref{fig:S3}(d) and (e) exhibit the $E_F$ dependence of $\sigma_{xy}$ for (d) $\gamma=5\times10^{-4}$ and (e) $\gamma=1\times10^{-4}$. 
The resulting $\sigma_{xy}$ is essentially the same as that for the flat edges shown in Figs.~4(b) and (c) of the main text.

\subsection*{Supplementary Note D. Edge states and the edge-induced Hall effect in the triple-$Q$ LC phase}

\begin{figure*}[!tp]
\centering
\includegraphics[width=0.658\textwidth,height=0.511\textheight,keepaspectratio]{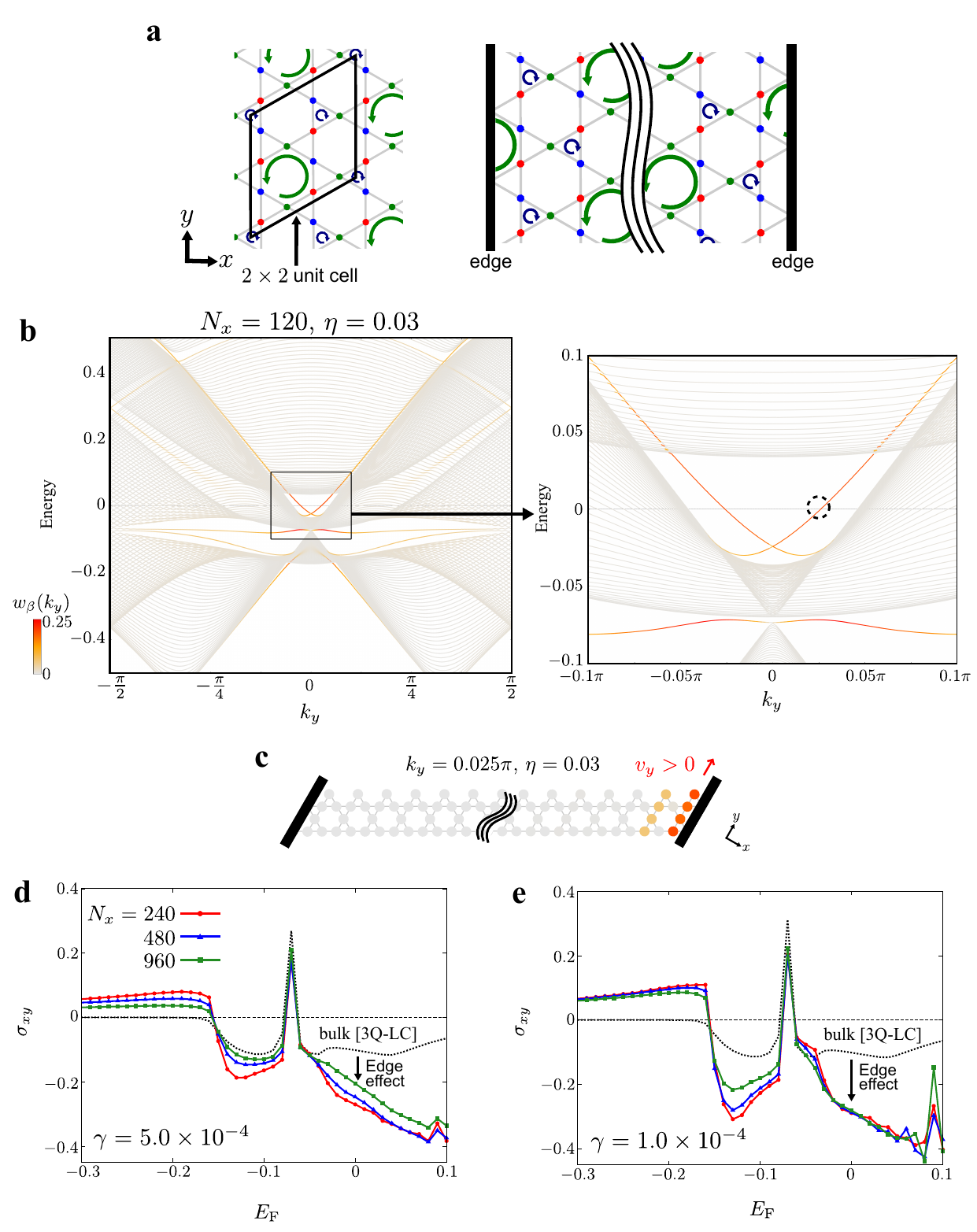}
\caption{{\bf Kagome-lattice model in the triple-$Q$ LC phase.} \ 
(a) Kagome-lattice model with $2\times2$ triple-$Q$ LC order. 
(b) Band structure for $\eta=0.03\,\mathrm{eV}$ and $N_x=120$, colored by the maximum site weight $w_\b(k_y)$. Portions of the edge branches overlap the projected bulk bands.
(c) Real-space probability distribution of the state circled in (b) at $k_y=0.025\pi$.
(d,e) Hall conductivity $\sigma_{xy}$ versus $E_F$ for (d) $\gamma=5\times10^{-4}$ and (e) $\gamma=1\times10^{-4}$. Dotted lines show the bulk response.
In the 3Q-LC phase, a gap of magnitude $\Delta=2\eta^2/|t|$ opens at $E=E_{\rm VHS}=-0.08$.
Within this small gap, the Hall conductivity is quantized at $\sigma_{xy}=1/\pi$, corresponding to a Chern number of unity.
}
\label{fig:S4}
\end{figure*}

We introduce $2\times2$ triple-$Q$ LC order of amplitude $\eta=0.03$~eV on all nearest-neighbor bonds [Fig.~\ref{fig:S4}(a)].
The doubling of the period along $y$ relative to the single-$Q$ phase halves the Brillouin zone along $k_y$.
For $N_x=120$, the $E_0(k_y)$ branches cross the Fermi level at $k_y\sim\pm0.03\pi$ [Fig.~\ref{fig:S4}(b)].
The state at $k_y=0.025\pi$ is concentrated near the right edge [Fig.~\ref{fig:S4}(c)].
Where the branches overlap the projected bulk bands, the finite-width spectrum alone cannot distinguish a bound edge state from an edge resonance in the limit $N_x\to\infty$.

%Consequently, the localized edge states that appeared within the single-$Q$ LC gaps become localized edge states embedded in the bulk bands of the triple-$Q$ LC model and cross $E_F$ at $k_y\sim\text{**}$. However, since the band hybridization caused by this folding is small, clearly localized edge states ($w_\b(k_y)\sim\text{**}$) do exist, as can be seen in Fig.~\ref{fig:S4}(b). Their real-space distributions are shown in Fig.~\ref{fig:S4}(c).

%Furthermore, the triple-$Q$ LC model exhibits localized edge states crossing $E_F$ at $k_y\sim\text{**}$. These arise because localized bands that were above $E_F$ in the single-$Q$ LC model shift to lower energy and cross $E_F$. Their real-space distributions are shown in Fig.~\ref{fig:S4}(c).

Figures~\ref{fig:S4}(d) and (e) compare $\sigma_{xy}$ for ribbons of widths $N_x=240$, 480 and 960 with the finite bulk Hall conductivity of the triple-$Q$ phase.
The difference between the ribbon and bulk Hall conductivities can be substantial even for $N_x=960$.

\subsection*{Supplementary Note E. Calculation methods for $\sigma_{xy}$, $M_{\mathrm{orb}}$, and $\sigma_{yyy}$}

This section presents the formulas used to calculate the intrinsic anomalous Hall response $\sigma_{xy}$, the uniform orbital magnetization $M_{\mathrm{orb}}$, the linear longitudinal conductivity $\sigma_{yy}$, and the second-order longitudinal conductivity $\sigma_{yyy}$. 

\subsubsection*{E1 Eigenstates, velocity matrix elements, and normalization}

Let $h(k_y)$ be the single-particle Hamiltonian excluding the chemical-potential term, and let $\epsilon_\b(k_y)$ and $\lvert u_\b\rangle$ be its eigenvalues and normalized eigenvectors, respectively. The eigenvalues of the Hamiltonian including $-\mu$ in the main text correspond to $\zeta_\b$.
\begin{equation}
\label{eq:SE1}
\begin{gathered}
h(k_y)\lvert u_\b\rangle=\epsilon_\b\lvert u_\b\rangle,\\
\zeta_\b=\epsilon_\b-\mu,\qquad f_\b=\frac1{e^{\zeta_\b/T}+1}.
\end{gathered}
\end{equation}

Here, $N_s$ denotes the number of sites in the unit cell, $N_k$ is the number of the momentum meshes, and $S_0=2\sqrt{3}/3$ is the area per site in units of $a_0^2$, with $a_0=1$.
In the bulk, $N_s=6$ for single-$Q$ LC order and $N_s=12$ for triple-$Q$ LC order.
For a ribbon of width $N_x$, $N_s=3N_x$ in the single-$Q$ phase and $N_s=6N_x$ in the triple-$Q$ phase because the period along the edge doubles.
The band indices $\b,\b'$ run over all $N_s$ states for a single spin component. The sums below include both edge and bulk states, and the factor $1/(N_kN_s)$ gives the site average. The velocity operator in the site representation is given by
\begin{equation}
\label{eq:SE2}
\begin{gathered}
\widehat v=i[h,\widehat r],\\
\langle i|\widehat v^{\mu}|j\rangle=-i(r_i^{\mu}-r_j^{\mu})h_{ij},
\qquad\mu=x,y.
\end{gathered}
\end{equation}

Including the intracell site coordinates in the Bloch phase and denoting the coordinate matrix in the open-boundary direction by $X$, we obtain
\begin{equation}
\label{eq:SE3}
\begin{aligned}
\widehat v^{x}(k_y)&=i[h(k_y),X],\\
\widehat v^{y}(k_y)&=\frac{\partial h(k_y)}{\partial k_y} ,
\end{aligned}
\end{equation}
\begin{equation}
\label{eq:SE4}
v_{\b\b'}^{\mu}(k_y)=\langle u_\b|\widehat{v}^{\mu}(k_y)|u_{\b'}\rangle .
\end{equation}
The momentum arguments are omitted below. 
For $\sigma_{xy}$ and $M_{\mathrm{orb}}$, we adopt the numerical normalization of Ref.~[S2].
$M_{\mathrm{orb}}$ is a quantity per site.

\subsubsection*{E2 Intrinsic anomalous Hall response at $T=0$}

We evaluate the Kubo--St\v{r}eda formula given in Ref.~[S2] using the velocity matrix elements for the kagome lattice with open boundaries. We assume a band-independent damping energy $\gamma=-\operatorname{Im}\Sigma^R>0$ and define
\begin{equation}
\label{eq:SE5}
\begin{gathered}
\Delta_{\b\b'}=\epsilon_\b-\epsilon_{\b'},\qquad D_\b^{\pm}=\zeta_\b\pm i\gamma,\\
C_{\b\b'}^{xy}=\operatorname{Im}[v_{\b'\b}^{x}v_{\b\b'}^{y}].
\end{gathered}
\end{equation}
\begin{equation}
\label{eq:SE6}
\sigma_{xy}=\sigma_{xy}^{\rm I}+\sigma_{xy}^{\rm IIa}+\sigma_{xy}^{\rm IIb} ,
\end{equation}
\begin{equation}
\label{eq:SE7}
\begin{aligned}
\sigma_{xy}^{\rm I}&=-\frac{e^2}{\hbar N_s S_0}\frac{g_s}{2\pi N_k}\sum_{k_y,\,\b\ne \b'} C_{\b\b'}^{xy}\\
 &\quad{}\times\operatorname{Im}\left[\frac{1}{D_\b^-D_{\b'}^+}\right] ,
\end{aligned}
\end{equation}
\begin{equation}
\label{eq:SE8}
\begin{aligned}
\sigma_{xy}^{\rm IIa}&=-\frac{e^2}{\hbar N_s S_0}\frac{g_s}{2\pi N_k}\sum_{k_y,\,\b\ne \b'}\frac{C_{\b\b'}^{xy}}{\Delta_{\b\b'}}\\
 &\quad{}\times\operatorname{Im}\left[\frac{\zeta_\b+\zeta_{\b'}-2i\gamma}{D_\b^-D_{\b'}^-}\right] ,
\end{aligned}
\end{equation}
\begin{equation}
\label{eq:SE9}
\begin{aligned}
\sigma_{xy}^{\rm IIb}&=\frac{e^2}{\hbar N_s S_0}\frac{g_s}{\pi N_k}\sum_{k_y,\,\b\ne \b'}\frac{C_{\b\b'}^{xy}}{\Delta_{\b\b'}^{2}}\\
 &\quad{}\times\operatorname{Im}\ln\left(\frac{D_\b^-}{D_{\b'}^-}\right) ,
\end{aligned}
\end{equation}
where $g_s=2$ is the spin degeneracy.
%Here, $N_s$ denotes the number of sites in the unit cell, 
%$N_k$ is the number of the momentum meshes,
%and $S_0=2\sqrt{3}/3$ is the area per site in units of $a_0^2$, with $a_0=1$.

Importantly, the relation $\sigma_{xy}=-\sigma_{yx}$ is satisfied because $C_{\b\b'}^{xy}=-C_{\b\b'}^{yx}$ due to the Hermiticity of the velocity operator.
Term I is the Fermi-surface term, whereas terms IIa and IIb are the Fermi-sea terms. 
For $\gamma\rightarrow0$, the relation $\sigma_{xy}=\sigma^{\rm IIb}_{xy}$ holds because of the relation $\sigma^{\rm I}_{xy}=-\sigma^{\rm IIa}_{xy}$.
Note that $\sigma^{\rm IIb}_{xy}$ is equivalent to the Berry curvature formula of the intrinsic anomalous Hall conductivity.
In contrast, when $\gamma$ is much larger than the typical band splitting at the Fermi level $\Delta$, the relation $\sigma_{xy}\approx\sigma^{\rm I}_{xy}\propto \gamma^{-2}$ is satisfied because of the relation $\sigma^{\rm IIb}_{xy}\approx-\sigma^{\rm IIa}_{xy}$; see Ref. [S3].
Here, $\Delta$ is naturally introduced as $\Delta\equiv \min_{\epsilon_{\b,\bm{k}}>E_F,\epsilon_{\b',\bm{k}}<E_F} \Delta_{\b\b'}(\bm{k})$.

For $\gamma \sim \Delta$, all three terms have to be calculated.
When $\gamma \lesssim \Delta$, 
$\sigma_{xy}$ is nearly independent of $\gamma$, and the relation $\sigma^{\rm I}_{xy}\approx\sigma^{\rm IIb}_{xy}\approx-\sigma^{\rm IIa}_{xy}$ holds [S3].

\begin{figure*}[!tp]
\centering
\includegraphics[width=0.658\textwidth,height=0.511\textheight,keepaspectratio]{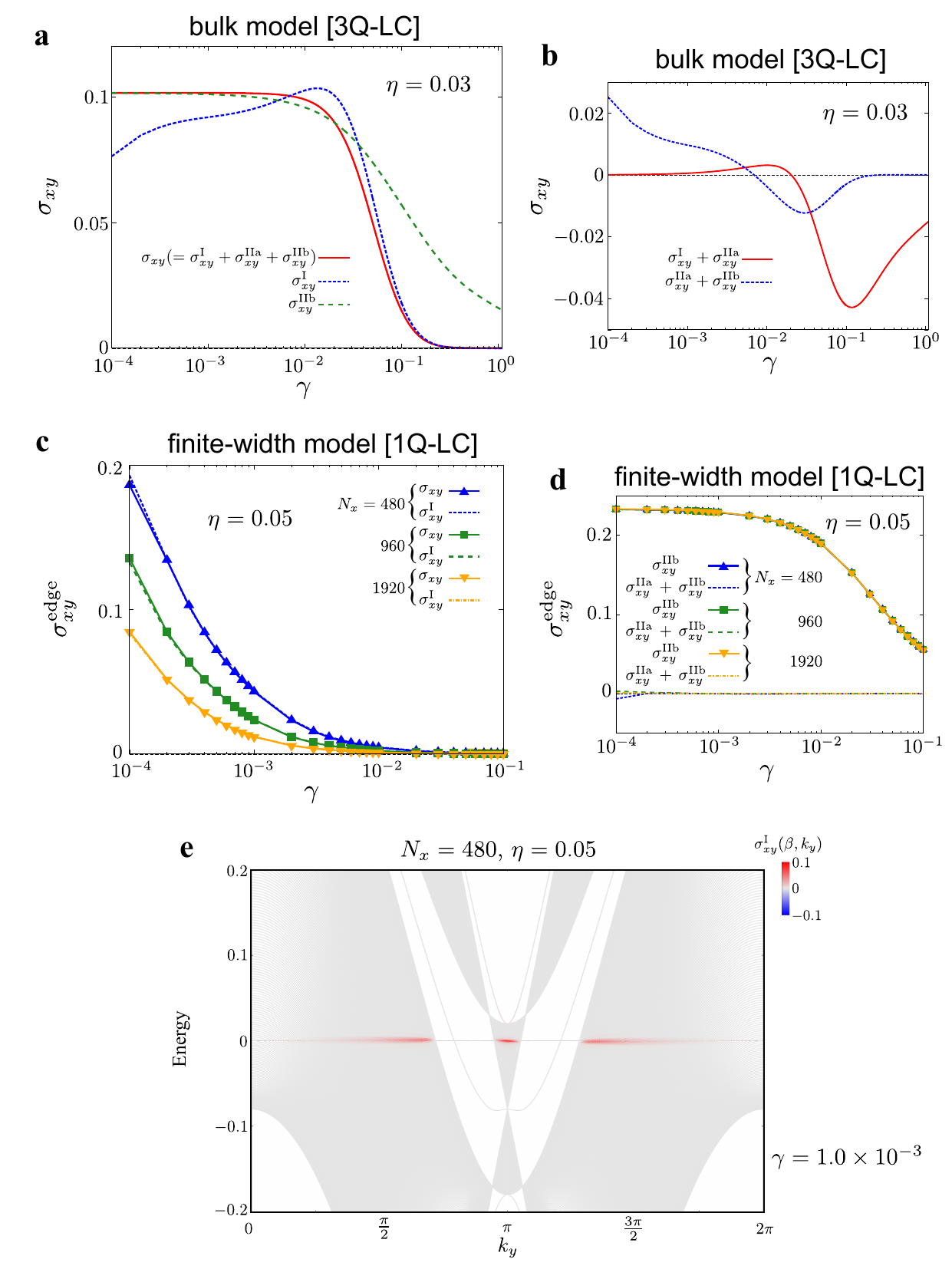}
\caption{{\bf Fermi-surface and Fermi-sea contributions to the Hall conductivity.} \
(a,b) Bulk triple-$Q$ phase with $\eta=0.03$. At small $\gamma$, terms I and IIa nearly cancel, leaving $\sigma_{xy}\approx\sigma^{\rm IIb}_{xy}$.
For $\gamma\gtrsim10^{-2}$, terms IIa and IIb nearly cancel and term I dominates.
(c,d) Single-$Q$ ribbons with flat edges and $\eta=0.05$.
The near cancellation of terms IIa and IIb in (d) accounts for the agreement between $\sigma_{xy}^{\rm edge}$ and $\sigma_{xy}^{\rm I}$ in (c).
(e) Band dispersion for $N_x=480$, $\eta=0.05$ and $\gamma=10^{-3}$.
The color indicates the contribution $\sigma^{\rm I}_{xy}(\b,k_y)$ after summation over the partner band $\b'\ne\b$.
}
\label{fig:S5}
\end{figure*}

In the present bulk CVS model without edges, the LC-induced band-folding gives rise to $\Delta\sim2|\eta|$.
Figure \ref{fig:S5} (a) shows the obtained $\sigma_{xy}$ in the bulk 3Q-LC phase with $\eta=0.03$. 
For $\gamma\lesssim10^{-2}$, the relation $\sigma_{xy}\approx \sigma^{\rm IIb}_{xy}$ is satisfied because $\sigma^{\rm I}_{xy}\approx-\sigma^{\rm IIa}_{xy}$; see Fig. \ref{fig:S5}(b).
In contrast, for $\gamma\gtrsim10^{-2}$, the relation $\sigma_{xy}\approx \sigma^{\rm I}_{xy}$ is satisfied because $\sigma^{\rm IIb}_{xy}\approx-\sigma^{\rm IIa}_{xy}$; see Fig. \ref{fig:S5}(b).

In a single-$Q$ ribbon, the closely spaced subbands near the Fermi level give $\Delta\sim10^{-4}$~eV for $N_x\sim2000$ (Figs.~2 and 3 of the main text).
The edge-induced Hall conductivity remains sensitive to $\gamma$ down to $\gamma\sim10^{-4}$~eV [Fig.~\ref{fig:S5}(c)].
For $10^{-4}<\gamma<10^{-1}$~eV, the two Fermi-sea terms nearly cancel, $\sigma^{\rm IIa}_{xy}+\sigma^{\rm IIb}_{xy}\approx0$ [Fig.~\ref{fig:S5}(d)], leaving $\sigma_{xy}\approx\sigma^{\rm I}_{xy}$.

Figure~\ref{fig:S5}(e) resolves $\sigma^{\rm I}_{xy}=\sum_{\b,k_y}\sigma^{\rm I}_{xy}(\b,k_y)$ by band and momentum.
At each $(\b,k_y)$, the plotted contribution includes the sum over all partner bands $\b'\ne\b$ in Eq.~\eqref{eq:SE7}.
Bulk-like states near the Fermi level contribute substantially, but this sum does not resolve the relative weights of edge--bulk and bulk--bulk processes.
Such contributions from extended states are allowed because the open boundaries break the combined symmetry $S=\Theta T_a$ of the single-$Q$ bulk.

In the single-$Q$ ribbons, the Fermi-surface term thus accounts for the strong damping dependence of $\sigma_{xy}^{\rm edge}$.
Its magnitude generally increases as $\gamma$ decreases in the regime $\gamma\gtrsim\Delta$.

\subsubsection*{\texorpdfstring{E3 Uniform orbital magnetization}{E3 Uniform orbital magnetization}}

The orbital magnetic moment term $m_\b$ and the Berry-curvature term $\Omega_\b$ of Ref.~[S2] are expressed in terms of the product of velocity matrix elements in Eq.~\eqref{eq:SE5} as
\begin{equation}
\label{eq:SE10}
m_\b=\sum_{\b'(\ne \b)}\frac{C_{\b\b'}^{xy}}{\Delta_{\b\b'}},\quad \Omega_\b=2\sum_{\b'(\ne \b)}\frac{C_{\b\b'}^{xy}}{\Delta_{\b\b'}^{2}} .
\end{equation}

For the present model, $\widehat{v}^{x}$ is evaluated using the commutator in Eq.~\eqref{eq:SE3}, and therefore $\Omega_\b$ is defined from matrix elements in this mixed real-space and momentum representation. The uniform orbital magnetization at finite temperature is given by
\begin{equation}
\label{eq:SE11}
\begin{aligned}
M_{\mathrm{orb}}(T)={}&\frac1{\pi N_kN_s}\sum_{k_y,\,\b}\bigl[m_\b f_\b\\
&+\Omega_\b T\ln(1+e^{-\zeta_\b/T})\bigr].
\end{aligned}
\end{equation}

At $T=0$, the sum over occupied states gives
\begin{equation}
\label{eq:SE12}
\begin{aligned}
M_{\mathrm{orb}}(0)={}&\frac1{\pi N_kN_s}\sum_{k_y,\b}\Theta(-\zeta_\b)\\
&\times[m_\b-\zeta_\b\Omega_\b].
\end{aligned}
\end{equation}
Here, $\Theta$ is the step function. Equation~\eqref{eq:SE11} is used for the orbital magnetization at $T=0.0025$ in the main text. When converting to physical units, the units of energy and site coordinates used in the numerical calculations must be treated consistently.

\subsubsection*{\texorpdfstring{E4 Linear and nonlinear longitudinal conductivities}{E4 Linear and nonlinear longitudinal conductivities}}

Following Ref.~[S4], we calculate the leading intraband responses at zero external magnetic field in the constant-relaxation-time approximation. We use the following conventions for the current expansion and relaxation time:
\begin{equation}
\label{eq:SE13}
j_y=\sigma_{yy}E_y+\sigma_{yyy}E_y^2+\cdots,\quad \tau=\frac{\hbar}{2\gamma} .
\end{equation}

The definition of the second-order coefficient $\sigma_{yyy}$ does not include an additional factor of $1/2$. With a spin degeneracy $g_s=2$ and the notation $f_\b^{\prime}=\left.\partial f/\partial\epsilon\right|_{\epsilon_\b}$, we obtain
\begin{equation}
\label{eq:SE14}
\sigma_{yy}=-\frac{e^2}{\hbar \gamma N_s S_0}\frac{g_s}{2N_k}\sum_{k_y,\,\b}f_\b^{\prime}v_{\b,y}^{2} ,
\end{equation}
\begin{equation}
\label{eq:SE15}
\sigma_{yyy}=\frac{e^3 a_0}{\hbar \gamma^2 N_s S_0} \frac{g_s}{4N_k}\sum_{k_y,\,\b}f_\b^{\prime}v_{\b,y}v_{\b,yy} .
\end{equation}
Here, $v_{\b,y}=v_{\b\b}^{y}=\partial\epsilon_\b/\partial k_y$ and $v_{\b,yy}=\partial^2\epsilon_\b/\partial k_y^2$, and at $T=0$, $f_\b^{\prime}=-\delta(\zeta_\b)$.

Instead of taking the second numerical derivative of the band dispersion, we can use the definition of quasi-Quantum Metric (qQM) in Ref.~[S4] to evaluate, for nondegenerate bands,
\begin{equation}
\label{eq:SE16}
\begin{gathered}
v_{\b,yy}={\tilde v}_{\b,yy}+2g_{\b,yy},\\
{\tilde v}_{\b,yy}=\left\langle u_\b\left|\frac{\partial^2 {\hat h}}{\partial k_y^2}\right|u_\b\right\rangle.
\end{gathered}
\end{equation}
Here, $g_{\b,yy}$ is the qQM defined as
\begin{equation}
\label{eq:SE17}
g_{\b,yy}=\sum_{\b'\ (\ne \b)}\frac{|v_{\b\b'}^{y}|^2}{\Delta_{\b\b'}} .
\end{equation}

For numerical study, we use the following expression with a finite $\gamma_{\mathrm{qQM}}$:
\begin{equation}
\label{eq:SE18}
g_{\b,yy}(\gamma_{\mathrm{qQM}})=\sum_{\b' \ (\ne \b)}\frac{|v_{\b\b'}^{y}|^2\Delta_{\b\b'}}{\Delta_{\b\b'}^{2}+\gamma_{\mathrm{qQM}}^{2}} .
\end{equation}
In Fig.~4(f), we show the numerical results of $\sigma_{yyy}$ for $\gamma_{\mathrm{qQM}}=1.0\times10^{-2}$.
The result is nearly unchanged for $\gamma_{\mathrm{qQM}}=1.0\times10^{-3}$.
Importantly, it is verified that over 99\% of $\sigma_{yyy}$ for $-0.2<E_F<0$ in Fig.~4(f) originates from the qQM term.
Therefore, the contribution from ${\tilde v}_{\b,yy}$ is negligible.

%Equations~\eqref{eq:SE14} and \eqref{eq:SE15} use the site-average convention. To convert to current density per unit area, $1/(N_kN_s)$ is replaced by $1/(N_kA_{\mathrm{rib}})$, where $A_{\mathrm{rib}}=N_x a_{\parallel}$ is the area of the ribbon unit cell. If spin is included in the band index, the factor $g_s$ must not be included again.

\subsection*{Supplementary Note F. $\sigma_{xy}$ in the presence of a kink in the single-$Q$ LC order}

\begin{figure*}[!tp]
\centering
\includegraphics[width=0.658\textwidth,height=0.483\textheight,keepaspectratio]{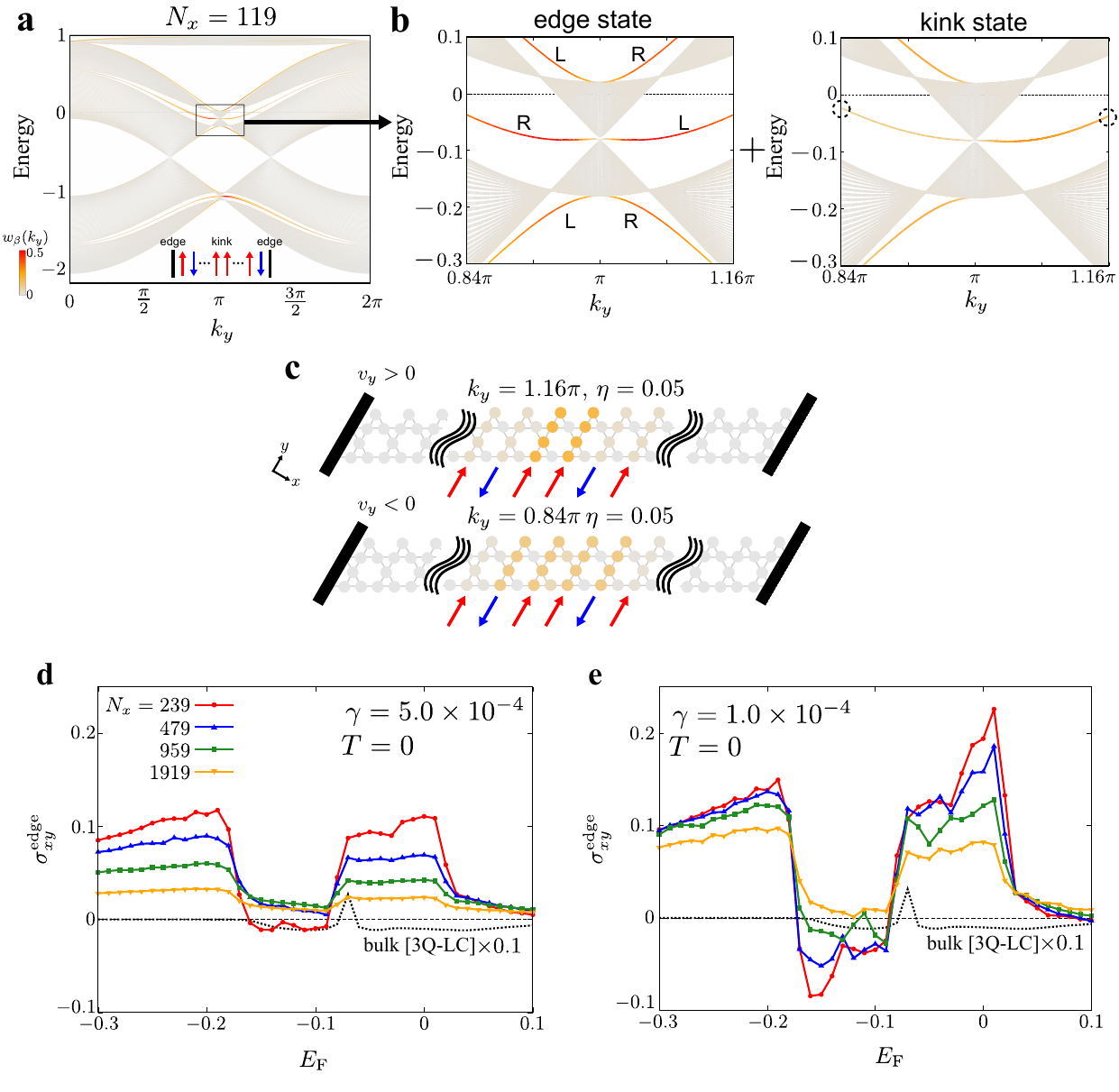}
\caption{{\bf Kagome lattice model in the presence of a kink in the single-$Q$ LC order.} \
(a) Band structure of finite-width kagome lattice with a kink in the single-$Q$ LC phase, with $\eta=0.05\,\mathrm{eV}$ and $N_x=119$. 
The color represents $w_\b(k_y)$. 
(b) Chiral edge-localized bands and chiral kink-localized bands near the van Hove energy. 
Both edge and kink localized bands break the symmetry $\delta k_y+\pi \leftrightarrow -\delta k_y+\pi$. 
(c) Real-space probability distribution corresponding to a kink-localized band. 
(d)(e) $E_F$ dependence of the Hall conductivity $\sigma_{xy}^{\rm edge}$ in the single-$Q$ LC order with a kink structure;
(d) $\gamma=5\times10^{-4}$ and (e) $\gamma=1\times10^{-4}$ for $N_x$=odd. 
The Hall response closely matches that for even $N_x$ without a kink in Figs.~4(b) and (c) of the main text. Both configurations have antiparallel edge currents.
}
\label{fig:S6}
\end{figure*}

The numerical calculations in this work have thus far treated the single-$Q$ LC order as a commensurate alternating order. In real materials, however, the LC order is believed to form domains and to deviate from perfect commensurability. In this section, we therefore consider the single-$Q$ LC order with the kink structure shown in Fig.~\ref{fig:S6}(a). At the kink in the central region, upward-oriented LC orders are adjacent to each other. Here, $N_x$ is taken to be odd.

Denoting the unit cells across the width by $m$ and the LC order parameter on their A--B bonds by $\delta t_{AB}(m)$, this arrangement is written as $\delta t_{AB}(m)=(-1)^m i\eta$. In this perfectly alternating arrangement, the parity of $N_x$ determines the LC configuration at the two edges, giving rise to the differences between the Hall response and orbital magnetization and the nonreciprocal response described above. In real materials, however, the LC configuration need not alternate perfectly throughout the sample. An internal kink allows the relative LC configuration at the two edges to be changed without changing the sample width. We therefore examine whether the response is primarily determined by the internal LC configuration or by the LC configuration at the two edges.

Specifically, we consider the configuration $\delta t_{AB}(m)=(-1)^m i\eta$ for $m\leq m_k$ and $\delta t_{AB}(m)=-(-1)^m i\eta$ for $m\geq m_k+1$.
We set $m_k=N_x/2 \ [(N_x+1)/2]$ when $N_x$ is even [odd].
This introduces a kink at $m=m_k$, $m_k+1$. 
The corresponding band structure is shown in Fig.~\ref{fig:S6}(a). The resulting localized bands can be divided into edge-localized bands and kink-localized bands, as shown in Fig.~\ref{fig:S6}(b).
Both are chiral localized bands that are asymmetric between $k_y>\pi$ and $k_y<\pi$. 
Figure~\ref{fig:S6}(c) shows the real-space probability distributions of the chiral kink states.

The relative directions of the edge currents control the dominant responses even in the presence of an internal kink.
For antiparallel currents, $\sigma_{xy}$ and $M_{\rm orb}$ are comparable to those in Figs.~4(b)--(d) of the main text, while $\sigma_{yyy}$ is small or zero.
For parallel currents, $\sigma_{yyy}$ is comparable to that in Fig.~4(f), while $\sigma_{xy}$ and $M_{\rm orb}$ are small or zero.
Figures~\ref{fig:S6}(d) and (e) illustrate this result for odd $N_x$ with a single kink.
The Hall response closely matches that for even $N_x$ without a kink [Figs.~4(b) and (c) of the main text], as both configurations have antiparallel edge currents.

\subsection*{Supplementary Note G. Correlation lengths along the $x$ direction for AB-, BC-, and CA-bond orders: $\xi_{AB,x}$, $\xi_{BC,x}$, $\xi_{CA,x}$}

In the main text, we mainly discuss the chiral edge state in the single-$Q$ LC phase: $\delta t_{BC}=\delta t_{CA}=0$.
On the other hand, many experiments report the realization of the triple-$Q$ LC phase in kagome metals: $|\delta t_{AB}|=|\delta t_{BC}|=|\delta t_{CA}|=\eta$.
SM~D shows chiral branches with substantial edge weight in finite-width ribbons with triple-$Q$ LC order.

Here, we explain that the relation $|\delta t_{AB}|\gg|\delta t_{BC}|=|\delta t_{CA}|$ can be realized near the flat edge along the AB direction, on the basis of the DW equation analysis and the GL free energy theory.
This result means that the single-$Q$ like LC order parameter is realized near the flat edge.

The GL free energy for the LC parameter at ${\bm Q}_m={\bm Q}^0_m+\bm{q}$ expanded to second order is 
\begin{eqnarray}
F_m^{(2)}&=& A_m({\bm Q})|\eta_m|^2
\nonumber \\
&=& (a+b_{m,x} q_x^2+b_{m,y} q_y^2)|\eta_m|^2 ,
\end{eqnarray}
where $m=$AB, BC, or CA.
Here, $a=a_0(T-T_{\rm LC})$ with $a_0>0$.
Also, both $b_{m,x}$ and $b_{m,y}$ are positive when the LC is commensurate.

According to Ref. [S5],
the relation $A_m({\bm Q}_m)=-1+1/\lambda({\bm Q}_m)$ is satisfied, where $\lambda({\bm Q}_m)$ is the DW equation eigenvalue for the LC order.
By setting $\lambda({\bm Q}_m)=\lambda_0 - c_{m,x} q_x^2 - c_{m,y} q_y^2$, we obtain $a=\lambda_0^{-1}-1$ and $b_{m,\mu}=(c_{m,\mu}\lambda_0^{-2})$ ($\mu=x,y$).
The coherence length is $\xi_{m,\mu}= \sqrt{b_{m,\mu}/|a|}$.
Therefore, $\xi_{m,x}/\xi_{m,y}=\sqrt{c_{m,x}/c_{m,y}}$.

\begin{figure*}[!tp]
\centering
\includegraphics[width=0.7\textwidth,height=0.245\textheight,keepaspectratio]{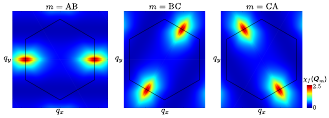}
\caption{{\bf Obtained $\chi_{f}({\bm Q}_m)$ ($m=$AB,BC,CA) by using the LC form factor.} \
This result indicates the relation $\xi_{{\rm AB},x}<\xi_{{\rm BC},x}=\xi_{{\rm CA},x}$, indicating the relation $|\delta t_{\rm AB}|\gg|\delta t_{\rm BC}|,|\delta t_{\rm CA}|$ near the flat edge parallel to the AB direction.
}
\label{fig:S7}
\end{figure*}

In Ref. [S6], the present authors derived the solution of the LC order based on the DW equation:
\begin{equation}
\begin{aligned}
&\lambda_{{\bm Q}_m} f_{{\bm Q}_m}^{ab}(k)= -T\sum_{k',a'b',a'',b''} I_{{\bm Q}_m}^{ab;a''b''}(k,k')\\
&\qquad{}\times G^{a''a'}(k'+{\bm Q}_m)G^{b''b'}(k'){\hat f}_{{\bm Q}_m}^{a'b'}(k'),
\end{aligned}
\end{equation}
where $\lambda_{{\bm Q}_m}$ is the eigenvalue, $f_{{\bm Q}_m}^{ab}(k)$ is the form factor, and ${\hat I}_{{\bm Q}_m}^{ab;a''b''}(k,k')$ is the kernel function.
$a,b, \cdots$ are the sublattice indices in the unit cell.
In Ref. [S6], the LC form factor is obtained by using the BO fluctuation exchange process for the kernel function.
This fact means that the kernel function is well approximated by using the LC form factor as follows: $I_{{\bm Q}_m}^{ab;a'b'}(k,k') \approx g_{{\bm Q}_m} f_{{\bm Q}_m}^{ab}(k)({\hat f}_{{\bm Q}_m}^{a'b'}(k))^*$.
Here, $g_{{\bm Q}_m}$ is a positive function, and the LC form factor for $m=$AB is given by
$f_{{\bm Q}_m^0}^{\rm AB}(k)= i (e^{i{k}_x/2}-e^{-i{k}_x/2})$ and $f_{{\bm Q}_m^0}^{\rm BA}(k)= -f_{{\bm Q}_m^0}^{\rm AB}(k)$. 
(Note that the BO form factor is given by $g_{{\bm Q}_m^0}^{\rm AB}(k)=-if_{{\bm Q}_m^0}^{\rm AB}(k)$ and $g_{{\bm Q}_m^0}^{\rm BA}(k)= g_{{\bm Q}_m^0}^{\rm AB}(k)$.)

Then, the eigenvalue is given by $\lambda_{{\bm Q}_m} = g_{{\bm Q}_m} \chi_{f}({\bm Q}_m)$,
where 
\begin{equation}
\begin{aligned}
&\chi_{f}({\bm Q}_m)= -T\sum_{k,ab,a'b'}(f_{{\bm Q}_m}^{ab}(k))^*\\
&\qquad{}\times G^{aa'}(k+{\bm Q}_m) G^{bb'}(k)f_{{\bm Q}_m}^{ab}(k)
\end{aligned}
\end{equation}
is the irreducible susceptibility with the LC form factors.
In general, $\chi_{f}({\bm Q}_m)$ exhibits prominent momentum dependence due to the Fermi surface nesting for ${\bm Q}_m\approx{\bm Q}_m^0$.
Therefore, the relation $\lambda_{{\bm Q}_m} \propto \chi_{f}({\bm Q}_m)$ approximately holds for ${\bm Q}_m\approx{\bm Q}_m^0$.

Figure \ref{fig:S7} is the obtained $\chi_{f}({\bm Q}_m)$ at $T=0.001$, based on the kagome lattice model with $(t,t')=(-0.5,0)$ and $E_F=E_{\rm vHS}+0.01$.
For $m=$AB, the contour of $\chi_f({\bm Q}_m)$ is elliptical.
Denoting the radii along the $k_x$ and $k_y$ directions by $R_{m,x}$ and $R_{m,y}$, respectively, we find $R_{{\rm AB},x}/R_{{\rm AB},y} \sim 3$.
Since $R_{m,\mu} \propto 1/\xi_{m,\mu}$, we obtain $\xi_{{\rm AB},x} \sim \xi_{{\rm AB},y}/3$.
Considering the $C_6$ symmetry, we find that
$\xi_{BC,x}^2=\xi_{AB,x}^2\cos^2\frac{2\pi}{3}+\xi_{AB,y}^2\sin^2\frac{2\pi}{3}$,
so the relation $\xi_{BC,x}^2\approx 7\xi_{AB,x}^2$ is obtained for $\xi_{{\rm AB},x} \approx \xi_{{\rm AB},y}/3$.
Thus, we obtain $\xi_{{\rm AB},x} < \xi_{{\rm BC},x} = \xi_{{\rm CA},x}$,

On the edge along AB direction, all the three LC orders suppressed.
The relation $\xi_{{\rm AB},x} < \xi_{{\rm BC},x} = \xi_{{\rm CA},x}$ means that the AB-component of the LC order recovers its bulk value over the shortest distance from the edge.
This result means that the single-$Q$ like LC order parameter is realized near the flat edge.

\subsection*{Supplementary Note H. Robustness of the edge-localized band $E_0(k_y)$ against the surface potential}

\begin{figure}[!htbp]
\centering
\includegraphics[width=\linewidth]{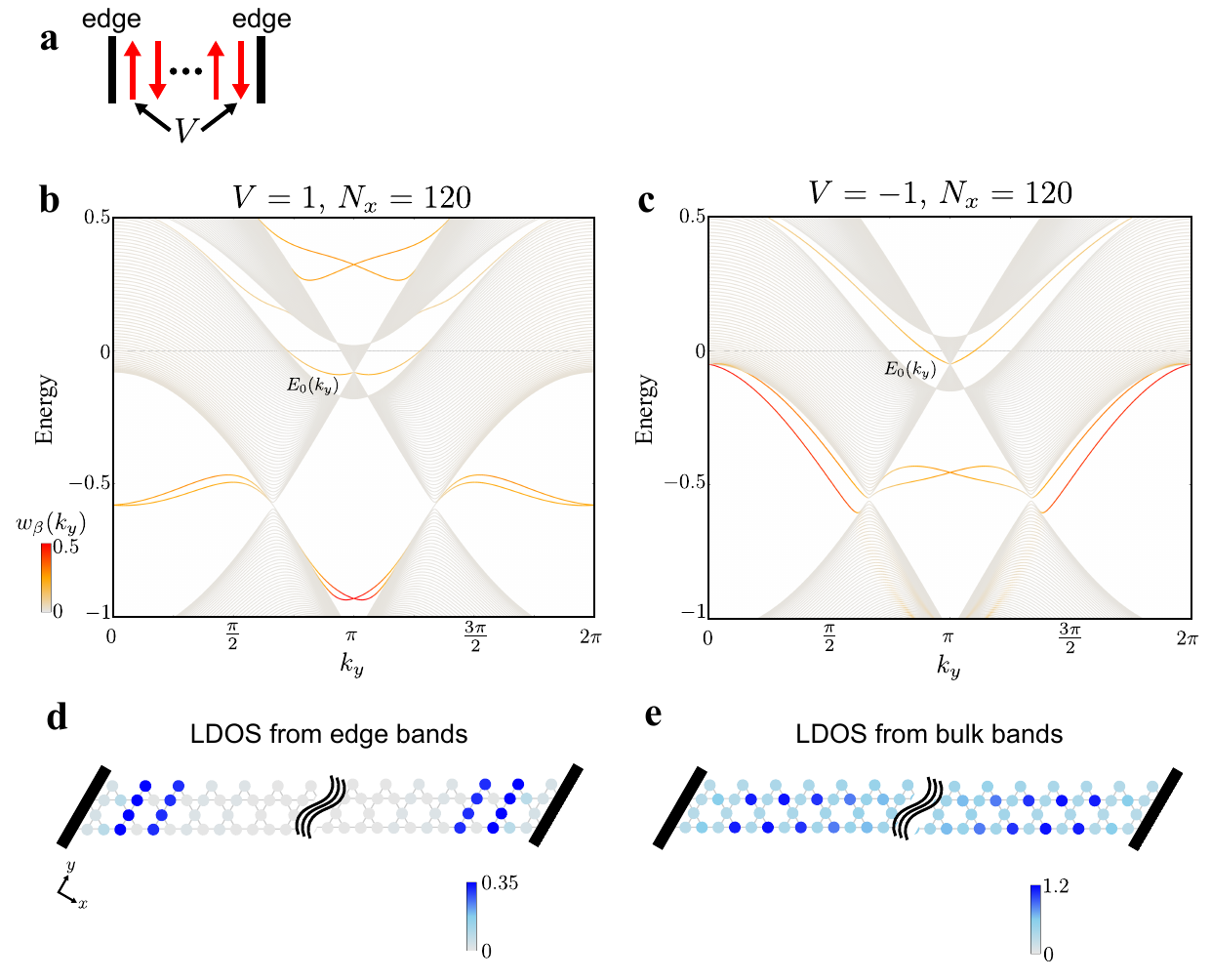}
\caption{
{\bf Robustness of the edge-localized band $E_0(k_y)$ against surface potentials.} \ 
(a) Introduction of additional onsite potential $V$ on the edge sites.
(b,c) Band structures obtained for (b) $V=+1$ and (c) $V=-1$, with $N_x=120$.
(d) LDOS at the Fermi level arising from the edge-localized band $E_0(k_y)$ for $V=-1$.
(e) LDOS at the Fermi level arising from the bulk bands for $V=-1$.
}
\label{fig:S8}
\end{figure}

In the present numerical study, we consider a kagome lattice with flat edges under open boundary conditions.
However, in real materials, the V atoms at the edges may experience an additional surface potential.
To examine its effect on the edge states, we introduce an additional onsite potential $V$ on the edge sites, namely, the A and B sublattices in the $m=1$ and $m=N_x$ unit cells;
see Fig.~\ref{fig:S8}(a).
Here, we perform numerical calculations for $V=+1$ and $V=-1$.
Figures~\ref{fig:S8}(b) and (c) show the resulting band structures for $V=+1$ and $V=-1$, respectively.

Interestingly, the edge-localized band $E_0(k_y)$, which emerges from $E_{\rm vHS}$ at $k_y=\pi$, remains within the gap between the split bulk bands.
In contrast, the other edge-localized bands $E_\pm(k_y)$, which emerge from $E_{\rm vHS}\pm2\eta$ at $k_y=\pi$, are strongly shifted by the surface potential $V$.
These results strongly suggest that the edge-localized band $E_0(k_y)$ in the LC phase, which is the central finding of the present study, is robust against surface potentials.

Figure~\ref{fig:S8}(d) shows the local density of states (LDOS) arising from the edge-localized band $E_0(k_y)$ at the Fermi level for $V=-1$.
For comparison, the LDOS arising from the bulk bands at the Fermi level is shown in Fig.~\ref{fig:S8}(e).
The chiral edge band retains substantial spectral weight at the Fermi level near the boundary even in the presence of the surface potential.
%Clarifying the role of these edge states in coherent chiral transport remains an important subject for future theoretical study.

%%%%%%%%%%%%%%%%%%%%%%%%%%%%%%%%%%%%%%%%%%%%%%%%%%%%
\noindent\begin{minipage}[t]{\linewidth}\small
\subsection*{Supplementary References}

\noindent\hangindent=2em\hangafter=1 [S1] 
R. Tazai, Y. Yamakawa, and H. Kontani, Drastic magnetic-field-induced chiral current order and emergent current-bond-field interplay in kagome metals, Proceedings of the National Academy of Sciences \textbf{121}, e2303476121 (2024).

\noindent\hangindent=2em\hangafter=1 [S2] S. Nakazawa, R. Tazai, Y. Yamakawa, S. Onari, and H. Kontani, ``Giant Impurity Effects on Charge Loop Current Order States in Kagome Metals,''
Phys. Rev. B {\bf 111}, 075161 (2025).

\noindent\hangindent=2em\hangafter=1 [S3] 
T. Tanaka, H. Kontani, M. Naito, T. Naito, D.S. Hirashima, K. Yamada, J. Inoue,
Study of Intrinsic Spin Hall Effect and Orbital Hall Effect in 4d- and 5d- Transition Metals,
Phys. Rev. B {\bf 77}, 165117 (2008).

\noindent\hangindent=2em\hangafter=1 [S4] R. Tazai, Y. Yamakawa, T. Morimoto, and H. Kontani, ``Quantum-metric-induced giant and reversible nonreciprocal transport phenomena in chiral loop-current phases of kagome metals,''
Proc. Natl. Acad. Sci. U.S.A {\bf 122}, e2503645122 (2025).

\noindent\hangindent=2em\hangafter=1 [S5] 
R. Tazai, S. Matsubara, Y. Yamakawa, S. Onari \& H. Kontani, Rigorous formalism for unconventional symmetry breaking in Fermi liquid theory and its application to nematicity in FeSe. \textit{Phys. Rev. B} {\bf 107}, 035137 (2023).

\noindent\hangindent=2em\hangafter=1 [S6] 
R. Tazai, Y. Yamakawa, and H. Kontani, Charge-loop current order and $Z_3$ nematicity mediated by bond order fluctuations in kagome metals, Nature Communications \textbf{14}, 7845 (2023).

\end{minipage}


\begin{thebibliography}{99}

\bibitem{Ortiz2020}
Ortiz, B. R. et al. CsV$_3$Sb$_5$: A $\mathbb{Z}_2$ topological kagome metal with a superconducting ground state. \textit{Phys. Rev. Lett.} \textbf{125}, 247002 (2020).

\bibitem{WilsonOrtiz2024}
Wilson, S. D. \& Ortiz, B. R. AV$_3$Sb$_5$ kagome superconductors. \textit{Nat. Rev. Mater.} \textbf{9}, 420--432 (2024).

\bibitem{STM}%K
Jiang, Y.-X. et al. Unconventional chiral charge order in kagome superconductor KV$_3$Sb$_5$. \textit{Nat. Mater.} {\bf 20}, 1353 (2021).

\bibitem{STM-Yin}%K,Cs
Deng, H. et al. Chiral kagome superconductivity modulations with residual Fermi arcs. \textit{Nature} {\bf 632}, 775 (2024).

\bibitem{STM-Mad}%Rb
Xing, Y. et al. Optical manipulation of the charge-density-wave state in RbV$_3$Sb$_5$. \textit{Nature} {\bf 631}, 60 (2024).

%\bibitem{STM-PRB1}%Cs
%Wang, Z. et al. Electronic nature of chiral charge order in the kagome superconductor CsV$_3$Sb$_5$. \textit{Phys. Rev. B} {\bf 104}, 075148 (2021).

%\bibitem{STM-PRB2}%Rb
%Shumiya, N. et al. Intrinsic nature of chiral charge order in the kagome superconductor RbV$_3$Sb$_5$. \textit{Phys. Rev. B} {\bf 104}, 035131 (2021).

\bibitem{Varma1997}
Varma, C. M. Non-Fermi-liquid states and pairing instability of a general model of copper oxide metals. \textit{Phys. Rev. B} \textbf{55}, 14554--14580 (1997).

\bibitem{Bourges2026}
Bounoua, D., Liège, W., Sidis, Y. \& Bourges, P. Orbital current signature using neutron diffraction. \textit{Int. J. Mod. Phys. B} \textbf{40}, 2640023 (2026).
%\url{https://doi.org/10.1142/S0217979226400230}

\bibitem{Park2021}
Park, T., Ye, M. \& Balents, L. Electronic instabilities of kagome metals: Saddle points and Landau theory. \textit{Phys. Rev. B} \textbf{104}, 035142 (2021).

\bibitem{ref3}
X. Feng, K. Jiang, Z. Wang, and J. Hu, Chiral flux phase in the Kagome superconductor $A\mathrm{V}_3\mathrm{Sb}_5$, Science Bulletin \textbf{66}, 1384--1388 (2021).
%\url{https://doi.org/10.1016/j.scib.2021.04.043}

\bibitem{ref4}
J.-W. Dong, Z. Wang, and S. Zhou, Loop-current charge density wave driven by long-range Coulomb repulsion on the kagome lattice, Physical Review B \textbf{107}, 045127 (2023).
%\url{https://doi.org/10.1103/PhysRevB.107.045127}

\bibitem{TazaiSciAdv2022}
Tazai, R., Yamakawa, Y., Onari, S. \& Kontani, H. Mechanism of exotic density-wave and beyond-Migdal unconventional superconductivity in kagome metal AV$_3$Sb$_5$ ($A$ = K, Rb, Cs). \textit{Sci. Adv.} \textbf{8}, eabl4108 (2022).

%\bibitem{Tan2021}
%Tan, H., Liu, Y., Wang, Z. \& Yan, B. Charge density waves and electronic properties of superconducting kagome metals. \textit{Phys. Rev. Lett.} \textbf{127}, 046401 (2021).

\bibitem{Tazai2}
R. Tazai, Y. Yamakawa, and H. Kontani, Charge-loop current order and $Z_3$ nematicity mediated by bond order fluctuations in kagome metals, Nature Communications \textbf{14}, 7845 (2023).
%\url{https://doi.org/10.1038/s41467-023-42952-6}

\bibitem{Wagner2023}
G. Wagner, C. Guo, P. J. W. Moll, T. Neupert, and M. H. Fischer, Phenomenology of bond and flux orders in kagome metals, 
Phys. Rev. B {\bf 108}, 125136 (2023).

\bibitem{Zhan2026}
J. Zhan, H. Hohmann, M. Dürrnagel, R. Fu, S. Zhou, Z. Wang, R. Thomale, X. Wu, and J. Hu, Loop Current Order on the Kagome Lattice,
Phys. Rev. Lett. {\bf 136}, 126001 (2026).

\bibitem{Tazai3}
R. Tazai, Y. Yamakawa, and H. Kontani, Drastic magnetic-field-induced chiral current order and emergent current-bond-field interplay in kagome metals, Proceedings of the National Academy of Sciences \textbf{121}, e2303476121 (2024).

\url{https://doi.org/10.1073/pnas.2303476121}

\bibitem{Denner2021}
M. M. Denner, R. Thomale, and T. Neupert, Analysis of Charge Order in the Kagome Metal AV$_3$Sb$_5$ (A=K,Rb,Cs),
Phys. Rev. Lett. {\bf 127}, 217601 (2021).

\bibitem{Fernandes2026}
Fernandes, R. M., Birol, T., Ye, M. \& Vanderbilt, D. Loop-current order in kagome metals. \textit{Nat. Phys.} \textbf{22}, 991--998 (2026).

%\bibitem{Zhan2026}
%Zhan, J. et al. Loop current order on the kagome lattice. \textit{Phys. Rev. Lett.} \textbf{136}, 126001 (2026).

\bibitem{Suetsugu}
S. Suetsugu et al.,
Microscopic evidence for imaginary charge density wave in a kagome metal
Nature Physics {\bf 22}, 1251 (2026).

\bibitem{Zheng2026}
X. Y. Feng, Z. Zhao, J. Dou, S. Li, J. Luo, J. Yang, H. T. Yang, H.-J. Gao, R. Zhou, G.-q. Zheng,
NMR evidence for a loop-current state with broken C$_6$ symmetry in the charge-ordered CsV$_3$Sb$_5$,
\textit{Phys. Rev. Lett.} (accepted 4 November 2026).
\mbox{\url{https://doi.org/10.1103/6pjy-bn4m}}

\bibitem{Asaba}
Asaba, T. et al. Evidence for an odd-parity nematic phase above the charge-density-wave transition in a kagome metal. \textit{Nat. Phys.} {\bf 20}, 40 (2024).

    \bibitem{mSR2}
Mielke III, C. et al. Time-reversal symmetry-breaking charge order in a kagome superconductor. \textit{Nature} {\bf 602}, 245 (2022).

    \bibitem{mSR4}
Guguchia, Z. et al. Tunable unconventional kagome superconductivity in charge ordered RbV$_3$Sb$_5$ and KV$_3$Sb$_5$. \textit{Nat. Commun.} {\bf 14}, 153 (2023).

\bibitem{mSR5}
J. N. Graham et al., 
Depth-dependent study of time-reversal symmetry-breaking in the kagome superconductor AV$_3$Sb$_5$,
Nature Communications {\bf 15}, 8978 (2024).

%\bibitem{Bourges}
%William Liege et al., 
%Search for orbital magnetism in the kagome superconductor CsV$_3$Sb$_5$ using neutron diffraction,
%Phys. Rev. B {\bf 110}, 195109 (2024).

\bibitem{ZhengSTM2026}
Zheng, J. et al. Local spectroscopy of loop current order in a kagome metal. \textit{Nat. Phys.} (2026).
\mbox{\url{https://doi.org/10.1038/s41567-026-03498-8}}

\bibitem{Xu2022}
Xu, Y. et al. Three-state nematicity and magneto-optical Kerr effect in the charge density waves in kagome superconductors. \textit{Nat. Phys.} \textbf{18}, 1470--1475 (2022).

\bibitem{Saykin2023}
Saykin, D. R. et al. High resolution polar Kerr effect studies of CsV$_3$Sb$_5$: Tests for time-reversal symmetry breaking below the charge-order transition. \textit{Phys. Rev. Lett.} \textbf{131}, 016901 (2023).

\bibitem{Elmers2025}
Elmers, H. J. et al. Chirality in the kagome metal CsV$_3$Sb$_5$. \textit{Phys. Rev. Lett.} \textbf{134}, 096401 (2025).

\bibitem{Cha2026}
Cha, J. et al. Evidence of time-reversal symmetry breaking above the charge density wave order in a kagome metal. \textit{Nat. Phys.} \textbf{22}, 1245--1250 (2026).

\bibitem{Yang2020}
Yang, S.-Y. et al. Giant, unconventional anomalous Hall effect in the metallic frustrated magnet candidate, KV$_3$Sb$_5$. \textit{Sci. Adv.} \textbf{6}, eabb6003 (2020).

\bibitem{Nakazawa-imp}
Nakazawa, S., Tazai, R., Yamakawa, Y., Onari, S. \& Kontani, H. Giant Impurity Effects on Charge Loop Current Order States in Kagome Metals. \textit{Phys. Rev. B} {\bf 111}, 075161 (2025).

\bibitem{Moll-KVS}
Chunyu Guo, Maarten R. van Delft, Martin Gutierrez-Amigo, Dong Chen, Carsten Putzke, Glenn Wagner, Mark H. Fischer, Titus Neupert, Ion Errea, Maia G. Vergniory, Steffen Wiedmann, Claudia Felser, Philip J. W. Moll,
Distinct switching of chiral transport in the kagome metals KV$_3$Sb$_5$ and CsV$_3$Sb$_5$,
npj Quantum Materials, {\bf 9}, 20 (2024)

\bibitem{Moll-NatPhys}
C. Guo et al., 
Correlated order at the tipping point in the kagome metal CsV$_3$Sb$_5$,
Nature Physics {\bf 20}, 579 (2024).

\bibitem{magnetotropic}
Gui, H. et al. Probing orbital magnetism of a kagome metal CsV$_3$Sb$_5$ by a tuning fork resonator. \textit{Nat. Commun.} {\bf 16}, 4275 (2025).

\bibitem{eMChA}
C. Guo et al., Switchable chiral transport in charge-ordered kagome metal $\mathrm{CsV}_3\mathrm{Sb}_5$, Nature \textbf{611}, 461--466 (2022).

\url{https://doi.org/10.1038/s41586-022-05127-9}

\bibitem{Tazai-eMChA}
Tazai, R., Yamakawa, Y., Morimoto, T. \& Kontani, H. Quantum-metric-induced giant and reversible nonreciprocal transport phenomena in chiral loop-current phases of kagome metals. \textit{Proc. Natl Acad. Sci. USA} {\bf 122}, e2503645122 (2025).

\bibitem{Nakazawa-QPI}
Nakazawa, S., Tazai, R., Yamakawa, Y., Onari, S. \& Kontani, H. Origin of switchable quasiparticle-interference chirality in loop-current phase of kagome metals measured by scanning-tunneling-microscopy. \textit{Nat. Commun.} {\bf 16}, 9545 (2025).

\bibitem{ref5}
C. Guo (Mark) et al., Many-body interference in kagome crystals, Nature \textbf{647}, 68 (2025).

\url{https://doi.org/10.1038/s41586-025-09659-8}

\bibitem{Varma2026}
C. M. Varma, 
$h/e$ flux quantization in metals due to Berry phase coherence, 
arXiv:2601.12223 (2026)

\bibitem{Tazai-chiralSC}
R. Tazai, Y. Yamakawa, and H. Kontani,
Nematic and chiral superconductivity emerging within the loop-current phase in kagome metals
Nature Communications {\bf 17}, 9114 (2026).

\bibitem{ZhouWang2022}
Zhou, S. \& Wang, Z. Chern Fermi pocket, topological pair density wave, and charge-$4e$ and charge-$6e$ superconductivity in kagom\'e superconductors. \textit{Nat. Commun.} \textbf{13}, 7288 (2022).

\bibitem{WangZengWang2025}
Z. Wang, K. Zeng, Z. Wang, Roton superconductivity from loop-current Chern metal on the kagome lattice. \textit{arXiv}\textbf{:2504.02751} (2025).

\bibitem{SDE-kagome}
T. Le et al., Superconducting diode effect and interference patterns in kagome $\mathrm{CsV}_3\mathrm{Sb}_5$, Nature \textbf{630}, 64--69 (2024).

\url{https://doi.org/10.1038/s41586-024-07431-y}

\bibitem{SDE-kagome2}
Ge, J. et al. Nonreciprocal superconducting critical currents with normal state field trainability in kagome superconductor CsV$_3$Sb$_5$. 
\textit{Nat. Commun.} (2026), doi:10.1038/s41467-026-72799-6.
(Preprint at https://arxiv.org/abs/2506.04601 (2025).)

\bibitem{LP1}
J. Ge et al., 
Charge-4e and Charge-6e Flux Quantization and Higher Charge Superconductivity in Kagome Superconductor Ring Devices,
Physical Review X {\bf 14}, 021025 (2024).

\bibitem{LP2}
S. Wang et al.,
Switchable half-quantum flux states in a ring of the kagome superconductor CsV$_3$Sb$_5$,
arXiv:2512.10010 (2025)

\bibitem{VarmaWang2023}
Varma, C. M. \& Wang, Z. Extended superconducting fluctuation region and $6e$ and $4e$ flux quantization in a kagome compound with a normal state of $3Q$ order. \textit{Phys. Rev. B} \textbf{108}, 214516 (2023).
%; Erratum \textit{Phys. Rev. B} \textbf{109}, 219902 (2024).

\bibitem{ref6}
J. Zeng, Q. Li, X. Yang, D.-H. Xu, and R. Wang, Chiral-Flux-Phase-Based Topological Superconductivity in Kagome Systems with Mixed Edge Chiralities, Physical Review Letters \textbf{131}, 086601 (2023).
%\url{https://doi.org/10.1103/PhysRevLett.131.086601}

    \bibitem{Shimura}
Shimura, K., Tazai, R., Yamakawa, Y., Onari, S. \& Kontani, H. Real-space loop current pattern in time-reversal-symmetry breaking phase in kagome metals. \textit{J. Phys. Soc. Jpn.} {\bf 93}, 033704 (2024).

\bibitem{TazaiPRB2021}
Tazai, R., Yamakawa, Y. \& Kontani, H. Emergence of charge loop current in the geometrically frustrated Hubbard model: A functional renormalization group study. \textit{Phys. Rev. B} \textbf{103}, L161112 (2021).

\bibitem{Kiesel2012}
Kiesel, M. L. \& Thomale, R. Sublattice interference in the kagome Hubbard model. \textit{Phys. Rev. B} \textbf{86}, 121105(R) (2012).

\bibitem{Kiesel2013}
Kiesel, M. L., Platt, C. \& Thomale, R. Unconventional Fermi surface instabilities in the kagome Hubbard model. \textit{Phys. Rev. Lett.} \textbf{110}, 126405 (2013).

\bibitem{Kang2022}
Kang, M. et al. Twofold van Hove singularity and origin of charge order in topological kagome superconductor CsV$_3$Sb$_5$. \textit{Nat. Phys.} \textbf{18}, 301--308 (2022).

\bibitem{Wang2013}
Wang, W.-S., Li, Z.-Z., Xiang, Y.-Y. \& Wang, Q.-H. Competing electronic orders on kagome lattices at van Hove filling. \textit{Phys. Rev. B} {\bf 87}, 115135 (2013). 

\bibitem{Nagaosa2010}
Nagaosa, N., Sinova, J., Onoda, S., MacDonald, A. H. \& Ong, N. P. Anomalous Hall effect. \textit{Rev. Mod. Phys.} \textbf{82}, 1539--1592 (2010).

\balance
\bibitem{Kontani-Yamada}
T. Tanaka, H. Kontani, M. Naito, T. Naito, D.S. Hirashima, K. Yamada, J. Inoue,
Study of Intrinsic Spin Hall Effect and Orbital Hall Effect in 4d- and 5d- Transition Metals,
Phys. Rev. B {\bf 77}, 165117 (2008).

%H. Kontani, T. Tanaka, and K. Yamada,
%Intrinsic anomalous Hall effect in ferromagnetic metals studied by the multi $d$-orbital tight-binding model,
%Phys. Rev. B {\bf 75}, 184416 (2007).

\bibitem{Murata2026}
Murata, Y., Tazai, R., Yamakawa, Y., Onari, S. \& Kontani, H. Microscopic origin of period-four stripe charge density wave in the kagome metal CsV$_3$Sb$_5$. \textit{Phys. Rev. B} \textbf{113}, 155108 (2026).

\bibitem{Haldane1988}
Haldane, F. D. M. Model for a quantum Hall effect without Landau levels: Condensed-matter realization of the ``parity anomaly''. \textit{Phys. Rev. Lett.} \textbf{61}, 2015--2018 (1988).

\bibitem{Hatsugai1993}
Hatsugai, Y. Chern number and edge states in the integer quantum Hall effect. \textit{Phys. Rev. Lett.} \textbf{71}, 3697--3700 (1993).

\bibitem{Sekh2026}
S. Sekh, A. M. Black-Schaffer, and A. Ptok,
Kagome edge states under lattice termination, spin-orbit coupling, and magnetic order,
Phys. Rev. B {\bf 113}, 235436 (2026).

\bibitem{Howard2021}
S. Howard, L. Jiao, Z. Wang, et al.,
Evidence for one-dimensional chiral edge states in a magnetic Weyl semimetal Co$_3$Sn$_2$S$_2$,
Nat. Commun. {\bf 12}, 4269 (2021).

\bibitem{Yin2022}
J.-X. Yin, Y.-X. Jiang, X. Teng, et al.,
Discovery of charge order and corresponding edge state in kagome magnet FeGe,
Phys. Rev. Lett. {\bf 129}, 166401 (2022).

\bibitem{DW_equation}
Tazai, R., Matsubara, S., Yamakawa, Y., Onari, S. \& Kontani, H. Rigorous formalism for unconventional symmetry breaking in Fermi liquid theory and its application to nematicity in FeSe. \textit{Phys. Rev. B} {\bf 107}, 035137 (2023).

% Uncited in the current manuscript.
%\bibitem{Huang2024}
%Huang, J., Tazai, R., Yamakawa, Y., Onari, S. \& Kontani, H. Low temperature phase transitions inside the CDW phase in the kagome metals AV$_3$Sb$_5$ ($A$ = Cs, Rb, K): Significance of mixed-type Fermi surface electron correlations. \textit{Phys. Rev. B} \textbf{109}, L041110 (2024).

\end{thebibliography}
\end{document}